\RequirePackage{fix-cm}
\documentclass[twocolumn,epjc3]{svjour3}  
\smartqed  
\usepackage{color}
\usepackage{xcolor}
\usepackage{url}
\usepackage{hyperref}
\usepackage{comment}
\RequirePackage{graphicx}
\RequirePackage{latexsym}
\RequirePackage[numbers,sort&compress]{natbib}

\usepackage{orcidlink}

\usepackage{amsmath}
\usepackage{upgreek}

\usepackage{multirow}
\usepackage{array}
\usepackage{tabularx}
\usepackage{tabularray}
\newcolumntype{C}[1]{>{\centering\arraybackslash}m{#1}}
\newcolumntype{L}[1]{>{\raggedright\arraybackslash}m{#1}}
\newcolumntype{Y}{>{\centering\arraybackslash}X}
\definecolor{TableHeader}{HTML}{DCE4EC}
\definecolor{GroupOne}{HTML}{BDCFDE}
\definecolor{RowOne}{HTML}{EFF5FA}
\definecolor{GroupTwo}{HTML}{BAD8CE}
\definecolor{RowTwo}{HTML}{EFF8F4}
\definecolor{GroupThree}{HTML}{E3D2BD}
\definecolor{RowThree}{HTML}{FAF5EE}
\definecolor{GroupMon}{HTML}{CFC6DF}
\definecolor{RowMon}{HTML}{F5F2F9}

\usepackage[switch]{lineno}
\usepackage{microtype}
\journalname{Eur. Phys. J. C}
\begin{document}

\title{Study of thermal annealing recovery of  silicon photomultipliers irradiated during LHC Run 3}

\author{
A.~Di~Mauro\,\orcidlink{0000-0003-0348-092X}\thanksref{b}
\and
R.~Liotino\,\orcidlink{0009-0006-1203-1500}\thanksref{a,d}
\and
M.~N.~Mazziotta\,\orcidlink{0000-0001-9325-4672}\thanksref{e1,a}
\and
E.~Nappi\,\orcidlink{0000-0003-2080-9010}\thanksref{a}
\and
N.~Nicassio\,\orcidlink{0000-0002-7839-2951}\thanksref{e2,a}
\and
M.~K.~Odeyinde\,\orcidlink{0009-0000-7264-2254}\thanksref{e}
\and
V.~Peskov\,\orcidlink{0000-0003-0594-4062}\thanksref{b}
\and
G.~Volpe\,\orcidlink{0000-0002-2921-2475}\thanksref{a,d}
}

\institute{\,CERN, the European Organization for Nuclear Research, Esplanade des Particules 1, 1211 Geneva, Switzerland\label{b}
\and 
\,Istituto Nazionale di Fisica Nucleare (INFN), Sezione di Bari, via Orabona 4, I-70126 Bari, Italy\label{a}
\and 
\,Dipartimento di Fisica dell'Universit\`a e del Politecnico di Bari, via Amendola 173, I-70126 Bari, Italy\label{d}
\and
\,Department of Physics, University of Oxford, Oxford OX1 3RH, United Kingdom\label{e}
}

\thankstext{e1}{e-mail: mazziotta@ba.infn.it (corresponding author)}
\thankstext{e2}{e-mail: nicola.nicassio@ba.infn.it (corresponding author)}

\date{Received: date / Accepted: date}

\maketitle

\begin{abstract}

Silicon photomultipliers (SiPMs) are increasingly used in a broad range of applications. Their use in high-radiation environments requires a detailed understanding of radiation-damage build-up and recovery mechanisms to ensure reliable long-term operation. Low-temperature operation and thermal annealing are commonly employed to mitigate the effects of radiation-induced defects and preserve detector performance.
We studied the radiation-damage build-up and annealing recovery in 18 Hamamatsu S13360 SiPMs with microcell pitches of 25, 50, and $75~\upmu$m, exposed to radiation in the ALICE experiment during the 2025 and 2026 LHC pp and Pb--Pb data-taking campaigns.
During the 2026 campaign, three SiPMs were operated at room temperature and their reverse current was monitored. The evolution of the reverse current and dark count rate (DCR) reflects the interplay between radiation-damage build-up and room-temperature annealing.
Dedicated measurements performed at $-40\,^\circ$C before and after annealing cycles at $80\,^\circ$C confirmed a substantial recovery from radiation-induced DCR degradation.
A phenomenological model combining radiation-damage build-up and thermal annealing was developed and provides a good description of the DCR evolution measured during the 2026 campaign.
The model and the results on cooling and annealing were used to investigate an operating scenario combining low-temperature operation with periodic high-temperature annealing under the conditions envisaged for the future ALICE~3 RICH detector.
\end{abstract}

\section{Introduction}
\label{sec:intro}

Silicon photomultipliers (SiPMs) are becoming one of the most widely adopted photosensors in particle physics, astroparticle physics, and medical imaging applications~\cite{Gundacker:2020cnv,Pestotnik:2024SiPM}. Their compactness, high photon detection efficiency, single-photon time resolution, low operating voltage, insensitivity to magnetic fields, and mechanical robustness make them attractive alternatives to conventional photomultiplier tubes and other vacuum-based photodetectors, such as microchannel plate photomultiplier tubes, in a broad range of detector systems. As a result, large-area SiPM-based photon detectors are being considered or already employed in several particle physics experiments.

A major limitation of SiPMs is their sensitivity to radiation damage~\cite{Garutti:2018hfu}. Exposure to ionizing and non-ionizing radiation creates defects at interfaces and in the silicon bulk, resulting in an increase of the reverse current and dark count rate (DCR), which can significantly degrade detector performance. The severity of these effects depends on the particle type, fluence, and operating conditions, and becomes a critical factor for experiments requiring long-term operation in high-radiation environments. 
This is particularly relevant for their use in ring-imaging Cherenkov (RICH) detectors, where single-photon detection is essential and an increased DCR can significantly jeopardize the reconstruction of Cherenkov photon patterns.

The effects of radiation damage on SiPM performance can be mitigated through low-temperature operation, down to cryogenic temperatures, combined with off-operation thermal annealing cycles~\cite{Tsang:2016cmc,DeAngelis:2022jgd}. Cooling is particularly effective in decreasing the DCR and is therefore considered for future detectors employing large SiPM arrays. At the same time, radiation-induced defects can be partially recovered through annealing, with the extent of recovery depending on both temperature and time elapsed after irradiation. The interplay between damage build-up and annealing must therefore be considered when assessing the long-term performance and lifetime of SiPM-based detectors. 

Most studies reported in the literature~\cite{Mitchell:2022scz,Calvi:2018ulw,Acerbi2023ProtonXray} are based on dedicated irradiation campaigns performed under controlled conditions using neutron, charged-particle, or photon irradiation facilities. Although these measurements provide valuable information on the radiation hardness of SiPMs, they do not fully reproduce the conditions encountered in operating experiments, where irradiation and annealing proceed simultaneously over extended periods. Long-term in-situ measurements are therefore particularly valuable, as they enable the evolution of sensor performance to be investigated under realistic operating conditions~\cite{ATLAS:2019epb,Zhang:2025ijg,Pena-Rodriguez:2026znm,Bornheim:2023cms,Witola2025}.

In this work, we present a study of radiation damage and annealing in Hamamatsu S13360 SiPMs with an active area of $3\times3~\mathrm{mm}^2$ and various microcell pitches. 
The SiPMs were installed in the ALICE experiment and exposed to radiation during the 2025 and 2026 LHC Run~3 data-taking campaigns, including pp collisions at $\sqrt{s}=13.6$~TeV and Pb--Pb collisions at $\sqrt{s_{\rm NN}}=5.36$~TeV. Various types of SiPMs were continuously biased and monitored at room temperature, allowing the interplay between radiation-damage build-up during LHC operation and room-temperature annealing to be investigated.
Additional DCR measurements at temperatures down to $-40\,^\circ$C, performed before and after thermal annealing at $80\,^\circ$C, provided further information on the recovery of SiPM performance following radiation damage.
The results allow different microcell pitches and operating overvoltages to be compared and provide the basis for developing a phenomenological model of radiation-damage build-up and recovery.

This work is motivated by ongoing studies on the development of the RICH detector for the ALICE~3 experiment in LHC Run~5~\cite{ALICE3_loi,Dainese:2925455,Altamura:2025ajm,NICASSIO2026171455}.
The detector design foresees arrays of SiPMs  with photon detection efficiency (PDE) of 40\% or higher at 450~nm. The  expected total fluence over their operating lifetime in terms of non-ionizing energy loss (NIEL) is approximately $6\times10^{11}$ 1-MeV neutron equivalents per cm$^2$, while the expected total ionizing dose (TID) is about 11~krad.
Defining a suitable operating strategy combining low-temperature operation with periodic high-temperature in-situ annealing cycles during periods without data taking, including technical stops, machine development periods and LHC shutdowns, is therefore crucial to limit the DCR increase during detector operation.

The paper is organized as follows. Section~\ref{sec:setup} describes the experimental setup, the measurements and the radiation environment in the ALICE experiment. The corresponding results are presented in Section~\ref{sec:res}. 
The SiPM ageing model and the evolution of the SiPM performance parameters are then presented in Section~\ref{sec:model}. Finally, the main conclusions are summarized in Section~\ref{sec:conc}.

\section{Methods}
\label{sec:setup}

\begin{table}[!t]
\centering
\begingroup
\footnotesize
\color{black}

\begin{tblr}{
  width=0.98\columnwidth,
  colspec={
    Q[c,m,wd=1.8cm]
    Q[c,m,wd=1.0cm]
    Q[c,m,wd=1.0cm]
    X[c,m,wd=1.0cm]
    Q[c,m,wd=1.0cm]
    Q[c,m,wd=1.0cm]
  },
  colsep=2pt,
  row{1}={bg=TableHeader, font=\scriptsize},
  row{2}={bg=RowOne},
  row{3}={bg=RowTwo},
  row{4-5}={bg=RowThree},
  cell{2}{1}={bg=GroupOne},
  cell{3}{1}={bg=GroupTwo},
  cell{4-5}{1}={bg=GroupThree},
  hlines={0.28pt,black!38},
  vlines={0.28pt,black!40},
  vline{1,2,3,4,5,6,7}={0.95pt,black!80},
  hline{1,2,3,4,6}={1.0pt,black!80},
}
Model &
{SPAD\\pitch\\($\upmu$m)} &
{$V_{\rm OV}$\\(V)} &
{PDE at\\450 nm (\%)} &
Gain ($\times 10^{6}$) &  {CT \\ prob. \\ (\%)} \\
S13360-3025 & 25 & 5 & 25 & 0.7 & 1 \\
S13360-3050 & 50 & 3 & 40 & 1.7 & 3 \\
S13360-3075 & 75 & 3 & 50 & 4.0 & 7 \\
S13360-3075 & 75 & 2 & 40 & 2.7 & 4 \\
\end{tblr}
\endgroup
\caption{Datasheet values of the PDE at 450~nm, gain, and optical crosstalk probability for the investigated Hamamatsu S13360 SiPMs at the indicated operating overvoltages~\cite{Hamamatsu_S13360}}
\label{tab:sipm}
\end{table}

Five variants of the Hamamatsu S13360 sensor were investigated, namely 3025CS, 3050CS, 3075CS, 3050UVE, and 3075UVE, covering various microcell (SPAD) pitches and optical-window configurations.
CS SiPMs were housed in ceramic packages with a protective layer of approximately $400~\upmu\mathrm{m}$-thick silicone resin~\cite{Hamamatsu_S13360}. In contrast, the UVE variants are optimized for higher PDE at wavelengths below $400~\mathrm{nm}$ and feature an approximately $500~\upmu\mathrm{m}$-thick quartz window coupled to SiPM through an approximately $150~\upmu\mathrm{m}$-thick resin layer.
The investigated devices span SPAD pitches of 25, 50, and $75~\upmu$m, allowing the influence of microcell geometry and operating overvoltage on radiation-induced DCR and subsequent annealing to be investigated.
Some of the datasheet specifications provided by the manufacturer for the investigated SiPM types are summarized in Table~\ref{tab:sipm}. 
The SiPMs have similar breakdown voltages of approximately 51~V at room temperature. At the same operating overvoltage, SiPMs with larger SPAD pitches provide higher PDE and gain. However, this comes at the cost of increased DCR and crosstalk (CT) probability. Operating larger-pitch SiPMs at lower overvoltages can therefore offer a favorable compromise, maintaining high PDE and gain while mitigating both DCR and crosstalk.

\begin{figure}[!t]
    \centering
    \includegraphics[width=0.9\linewidth]{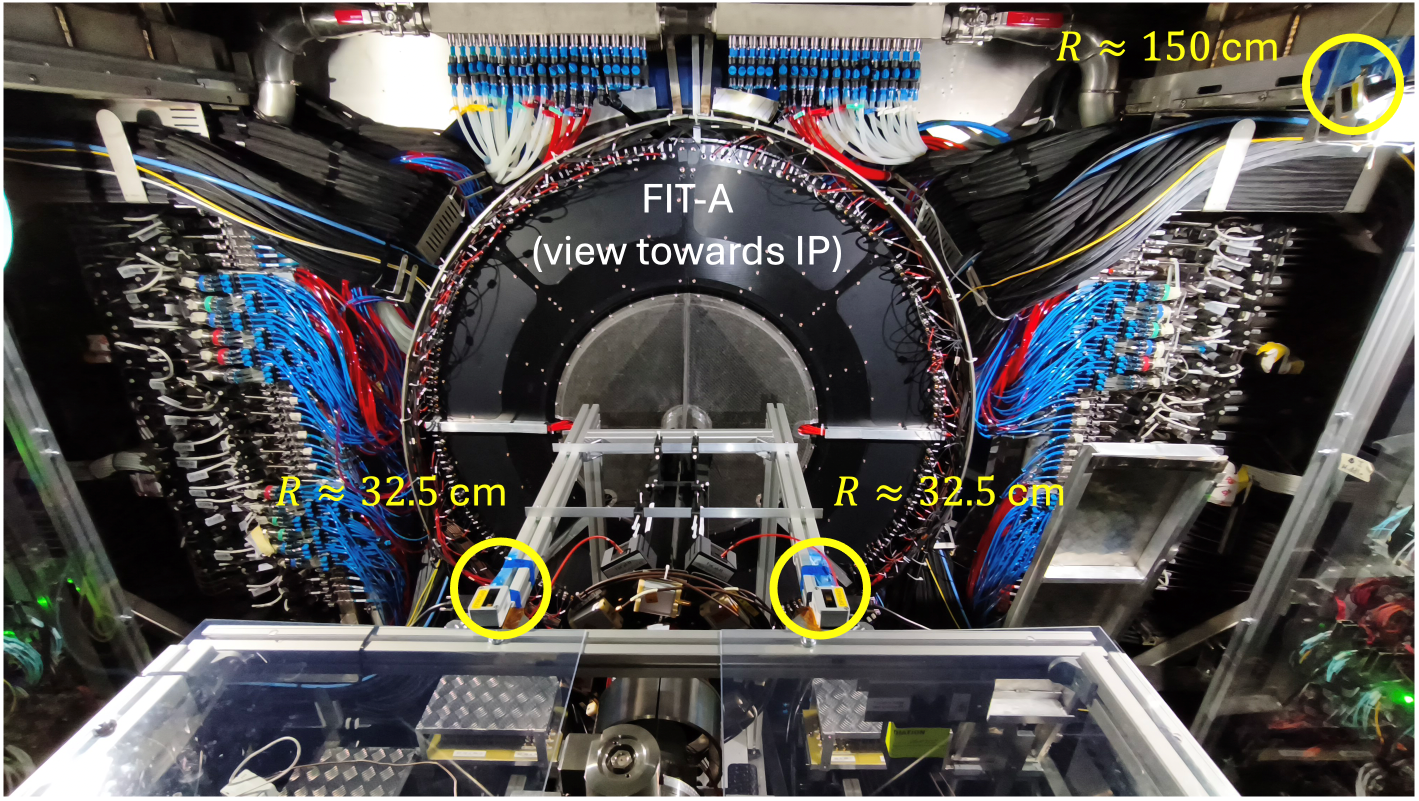}
    \includegraphics[width=0.9\linewidth]{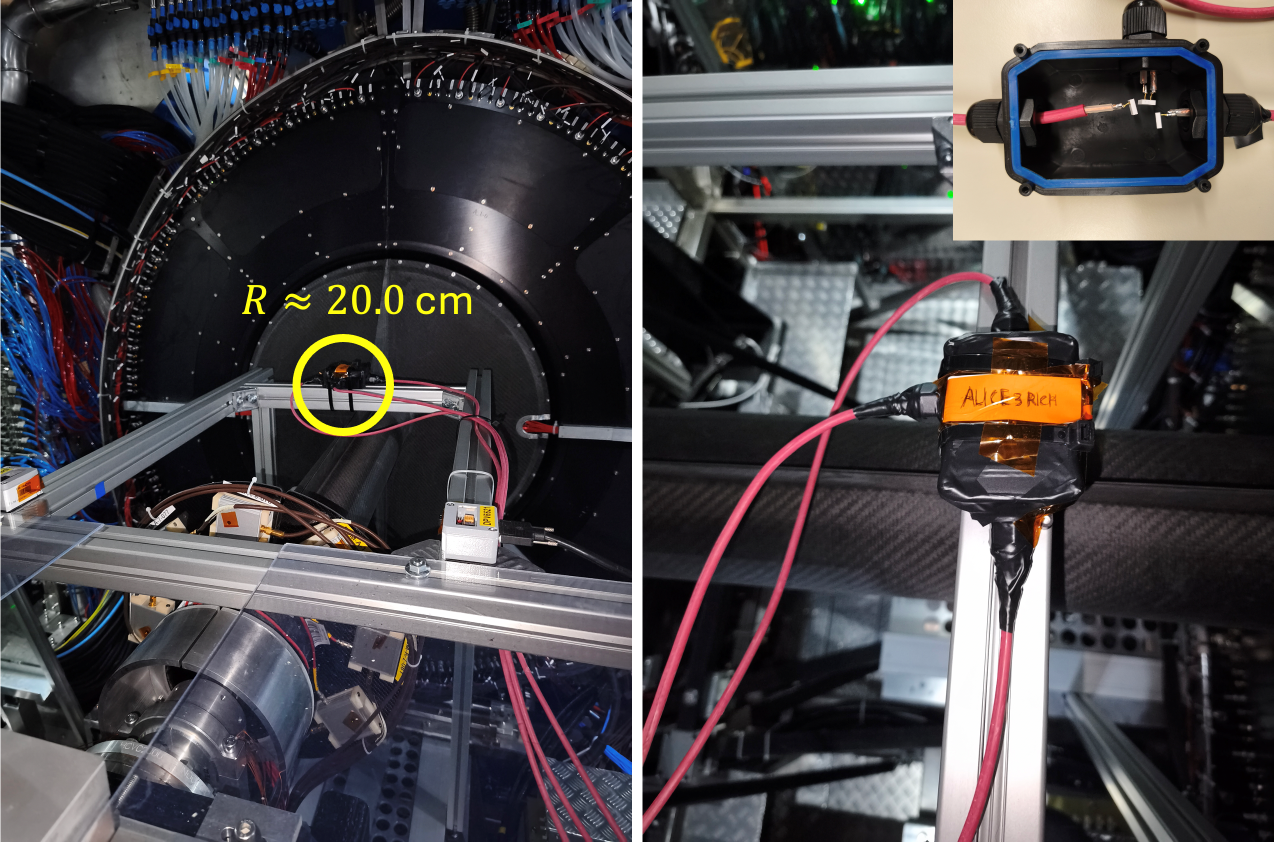}
    \caption{Experimental setups installed in the ALICE experiment during the 2025 (top) and 2026 (bottom) irradiation campaigns. The 2026 setup is shown together with a close-up view of the sensor enclosure and readout cabling. The locations of the installed SiPMs are circled in yellow.}
    \label{fig:setup}
\end{figure}

The irradiation study was performed during LHC Run 3, from July to December 2025 and from February to June 2026, corresponding to two consecutive data-taking periods separated by the winter shutdown.
During the first campaign, 15 SiPMs were installed in three holders (hereafter BAG1, BAG2, and BAG3), each containing five SiPMs, one of each investigated sensor model. The SiPMs were positioned on the A-side ALICE miniframe,
beyond the Fast Interaction Trigger (FIT)~\cite{Melikyan2025FIT} with respect to the interaction point, as illustrated in Figure~\ref{fig:setup}. BAG1 and BAG2 were located at about 32.5~cm from the LHC beam pipe, while BAG3 was installed at about 150~cm.

At the end of the 2025 campaign, the sensors were retrieved, characterized, and annealed before being reinstalled in 2026. BAG1 and BAG3 retained their original positions, whereas BAG2 was moved to approximately 20~cm from the beam pipe. Three additional SiPMs (S13360-3025CS, 3050CS, and 3075CS), hereafter referred to as MON SiPMs, were installed at the same distance for continuous I--V monitoring. The SiPMs in BAG1, BAG2, and BAG3 remained unbiased and at ambient temperature during both irradiation campaigns, with I--V measurements performed before installation and after retrieval. Their reinstallation allowed the effects of successive irradiation and annealing cycles to be investigated. 

During the 2026 campaign, the three MON SiPMs were operated at a constant overvoltage of approximately 3~V. Their reverse current and the local temperature were remotely monitored during LHC operation, while complete I--V scans were performed regularly, typically once per day, to follow the evolution of the breakdown voltage and dark current during irradiation and annealing. The bias voltage was supplied and the reverse current measured through long cables using an ISEG SHR high-voltage source-measure unit~\cite{iseg:SHR}, located in the ALICE Counting Room~4, outside the ALICE experiment. 

The SiPM installation locations were selected in close proximity to passive PH-RADMON dosimeters in the ALICE experiment~\cite{Mateu:2018PHRADMON}. These sensors employ REM250 radiation-sensitive field-effect transistors (RadFETs) to measure the TID and Si-2 silicon p-i-n diodes to determine the NIEL. 
The integrated TID and NIEL values for each campaign, together with their cumulative values for each tested SiPM, are summarized in Table~\ref{tab:setup}. Both decrease with increasing distance from the beam pipe, allowing the SiPM performance to be studied under different irradiation conditions. The highest fluence was recorded for the BAG2 SiPMs, which accumulated a TID of 48.35~Gy and a NIEL of $5.62\times10^{10}$~1-MeV n$_{\mathrm{eq}}$/cm$^2$ over the two campaigns. The MON SiPMs, used only during the 2026 campaign, accumulated 22.53~Gy and $2.19\times10^{10}$~1-MeV n$_{\mathrm{eq}}$/cm$^2$, respectively.

The integrated luminosity delivered at the ALICE interaction point during the 2025 and 2026 irradiation campaigns, including pp collisions at $\sqrt{s}=13.6$~TeV and Pb--Pb collisions at $\sqrt{s_{\rm NN}}=5.36$~TeV, is summarized in Table~\ref{tab:integrated_luminosity}.
The Pb--Pb luminosity was converted to pp-equivalent luminosity using scaling factors derived from FLUKA simulations~\cite{CERN-LHCC-2024-004}, corresponding to the pp luminosity required to produce the same estimated radiation damage in terms of neutron-equivalent fluence.

At the end of both irradiation campaigns, the SiPMs were removed from the ALICE experiment and characterized through I--V measurements in dark conditions in a Binder MKFT~720 climatic chamber~\cite{BINDER:MKFT720}. Measurements were performed at $+25\,^\circ$C and $-40\,^\circ$C. The SiPMs were then annealed at $+80\,^\circ$C for 18 days and characterized again through I--V measurements at $-40\,^\circ$C to evaluate the performance recovery  following thermal annealing.

\begin{table*}[!t]
\centering
\begingroup
\footnotesize
\color{black}

\begin{tblr}{
  width=0.95\textwidth,
  colspec={Q[c,m]Q[l,m]*{2}{Q[c,m]}*{6}{X[c,m]}},
  row{1-2}={bg=TableHeader},
  row{3-7}={bg=RowOne},
  row{8-12}={bg=RowTwo},
  row{13-17}={bg=RowThree},
  row{18-20}={bg=RowMon},
  cell{3-7}{1}={bg=GroupOne},
  cell{8-12}{1}={bg=GroupTwo},
  cell{13-17}{1}={bg=GroupThree},
  cell{18-20}{1}={bg=GroupMon},
  hlines={0.28pt,black!38},
  vlines={0.28pt,black!40},
  vline{1,2,3,5,8,11}={0.95pt,black!80},
  hline{1,3,8,13,18,21}={1.0pt,black!80},
}

\SetCell[r=2]{c,m} Group &
\SetCell[r=2]{c,m} SiPM &
\SetCell[c=2]{c} Radius (cm) & &
\SetCell[c=3]{c} TID (Gy) & & &
\SetCell[c=3]{c} NIEL ($10^{10}$ 1-MeV $\mathrm{n_{eq}/cm^2}$) & & \\

& & 2025 & 2026 &
2025 & 2026 & Total &
2025 & 2026 & Total \\

\SetCell[r=5]{c,m} BAG1 & S13360-3025CS &
\SetCell[r=5]{c,m} 32.5 &
\SetCell[r=5]{c,m} 32.5 &
\SetCell[r=5]{c,m} 23.76 &
\SetCell[r=5]{c,m} 15.69 &
\SetCell[r=5]{c,m} 39.45 &
\SetCell[r=5]{c,m} 3.25 &
\SetCell[r=5]{c,m} 1.61 &
\SetCell[r=5]{c,m} 4.86 \\

& S13360-3050CS  & & & & & & & & \\
& S13360-3075CS  & & & & & & & & \\
& S13360-3050UVE & & & & & & & & \\
& S13360-3075UVE & & & & & & & & \\

\SetCell[r=5]{c,m} BAG2 &
S13360-3025CS &
\SetCell[r=5]{c,m} 32.5 &
\SetCell[r=5]{c,m} 20.0 &
\SetCell[r=5]{c,m} 25.82 &
\SetCell[r=5]{c,m} 22.53 &
\SetCell[r=5]{c,m} 48.35 &
\SetCell[r=5]{c,m} 3.43 &
\SetCell[r=5]{c,m} 2.19 &
\SetCell[r=5]{c,m} 5.62 \\

& S13360-3050CS  & & & & & & & & \\
& S13360-3075CS  & & & & & & & & \\
& S13360-3050UVE & & & & & & & & \\
& S13360-3075UVE & & & & & & & & \\

\SetCell[r=5]{c,m} BAG3 &
S13360-3025CS &
\SetCell[r=5]{c,m} 150 &
\SetCell[r=5]{c,m} 150 &
\SetCell[r=5]{c,m} 1.05 &
\SetCell[r=5]{c,m} 0.69 &
\SetCell[r=5]{c,m} 1.74 &
\SetCell[r=5]{c,m} 0.50 &
\SetCell[r=5]{c,m} 0.25 &
\SetCell[r=5]{c,m} 0.75 \\

& S13360-3050CS  & & & & & & & & \\
& S13360-3075CS  & & & & & & & & \\
& S13360-3050UVE & & & & & & & & \\
& S13360-3075UVE & & & & & & & & \\

\SetCell[r=3]{c,m} MON &
S13360-3025CS &
\SetCell[r=3]{c,m} -- &
\SetCell[r=3]{c,m} 20.0 &
\SetCell[r=3]{c,m} -- &
\SetCell[r=3]{c,m} 22.53 &
\SetCell[r=3]{c,m} 22.53 &
\SetCell[r=3]{c,m} -- &
\SetCell[r=3]{c,m} 2.19 &
\SetCell[r=3]{c,m} 2.19 \\

& S13360-3050CS & & & & & & & & \\
& S13360-3075CS & & & & & & & & \\

\end{tblr}
\endgroup
\caption{Irradiation conditions for the 18 Hamamatsu SiPMs exposed in the ALICE experiment during the 2025 and 2026 LHC data-taking campaigns. The radial distances from the beam line, TID and NIEL, expressed as 1-MeV n$_{\mathrm{eq}}$/cm$^2$ fluence, are reported separately for each campaign, together with the cumulative radiation exposure for the SiPMs irradiated in both years.}
\label{tab:setup}
\end{table*}

\begin{table}[t]
\centering

\begingroup
\small
\color{black}

\begin{tblr}{
  width=0.50\columnwidth,
  colspec={
  Q[c,m]  
  Q[c,m]  
  X[c,m]             
  Q[c,m]  
  }, 
  colsep=1pt,
  rowsep=4pt,
  row{1-2}={bg=TableHeader},
  row{2}={font=\fontsize{7}{8}},
  row{3}={bg=RowOne},
  row{4}={bg=RowTwo},
  cell{3}{1}={bg=GroupOne},
  cell{4}{1}={bg=GroupTwo},
  hlines={0.35pt,black!45},
  vlines={0.35pt,black!45},
  vline{1,2,5}={0.95pt,black!80},
  hline{1,3,5}={0.95pt,black!80},
}

\SetCell[r=2]{c,m} Year &
\SetCell[c=3]{c} Integrated luminosity & & \\
& \mbox{pp ($\mathrm{pb}^{-1}$)} &
\mbox{Pb--Pb ($\mathrm{nb}^{-1}$)} &
\mbox{Total pp equiv. ($\mathrm{pb}^{-1}$)} \\

2025 & 41.9 & 2.09 & 56.4 \\
2026 & 31.8 & 1.96 & 45.4 \\

\end{tblr}
\endgroup
\caption{Delivered integrated luminosity during the 2025 and 2026 LHC data-taking campaigns for the SiPM irradiation periods at ALICE. The values for pp and Pb--Pb are reported, together with the resulting total pp-equivalent luminosity~\cite{CERN-LHCC-2024-004}.}
\label{tab:integrated_luminosity}

\end{table}

For each SiPM and at each operating temperature, the breakdown
voltage $V_{\mathrm{bd}}$ was extracted from the measured
I--V characteristics by evaluating the logarithmic
derivative of the current using a central finite-difference
approximation. The resulting response was fitted as function of $V_\text{bd}$ according to the equation
\begin{equation}
    \frac{d}{dV_{\mathrm{bias}}}
    \ln\left(\frac{I}{1\,\mathrm{nA}}\right)
    =
    \frac{2}{V_{\mathrm{bias}}-V_{\mathrm{bd}}},
    \qquad V_{\mathrm{bias}}>V_{\mathrm{bd}}.
    \label{eq:breakdown_derivative}
\end{equation}
The average breakdown voltages measured at $-40\,^\circ$C and
$25\,^\circ$C are approximately 48.0 and 51.5~V, respectively,
consistent with the breakdown-voltage temperature coefficient
of approximately 54~mV/$^\circ$C specified by the manufacturer. No significant change in $V_{\mathrm{bd}}$ was observed for any of the investigated SiPMs between the pre- and post-irradiation measurements.

The DCR at a given overvoltage $V_{\rm OV}$ is derived from the dark current $I_{\rm dark}$ according to
\begin{equation}
\mathrm{DCR}(V_{\rm OV}) = \frac{I_{\rm dark}(V_{\rm OV})} {q_\text{e} \times G(V_{\rm OV}) \times \mathrm{ECF}(V_{\rm OV})}, 
\label{eq:DCR}
\end{equation}
where $q_\text{e}$ is the elementary charge, $G$ is the SiPM gain, and ECF is the excess charge factor accounting for correlated noise contributions, such as optical crosstalk and afterpulsing. In the present analysis, the dark current $I_{\rm dark}$ is the Geiger-mode dark current as obtained from the measured reverse current after subtracting the average current measured in the pre-breakdown region ($V_{\rm bias}<V_{\rm bd}-1.5$~V), where Geiger multiplication is absent and the measured current is dominated by the leakage current of the device.
In the following analysis, the SiPM gain is assumed to remain unchanged during the irradiation campaigns, consistent with previous studies reporting no significant gain variations at comparable irradiation levels~\cite{Altamura:2022SiPM,Merzi:2024SiPM}. The nominal gain values provided by the manufacturer at the corresponding operating overvoltages are used to convert the measured $I_{\rm dark}$ into DCR according to Eq.~(\ref{eq:DCR}).
The ECF can be expressed as $\text{ECF}=1+\text{CN}$, where CN is the correlated-noise contribution.
Since the correlated-noise probability is expected to be only a few percent for the investigated SiPMs and operating conditions, no attempt was made to correct the measured current for this effect. Consequently, throughout this work the term DCR refers to the effective overall dark count rate of the SiPMs, including both primary dark counts and any residual contribution from correlated avalanches, unless otherwise specified.
Moreover, the DCR is normalized to the SiPM 9~mm$^2$ active area and expressed in MHz/mm$^2$, allowing the results to be scaled to different sensor sizes under the assumption that DCR increases linearly with the active area.
The measured DCR values for the 18 investigated SiPMs before irradiation ranged from approximately 41 to 82~kHz/mm$^2$ at $25\,^\circ$C and from 0.24 to 0.49~kHz/mm$^2$ at $-40\,^\circ$C, with the 25, 50, and 75~$\upmu$m SiPMs operated at overvoltages of 5, 3, and 3~V, respectively. 

\begin{figure}[!t]
    \centering
    \includegraphics[scale=0.18]
    {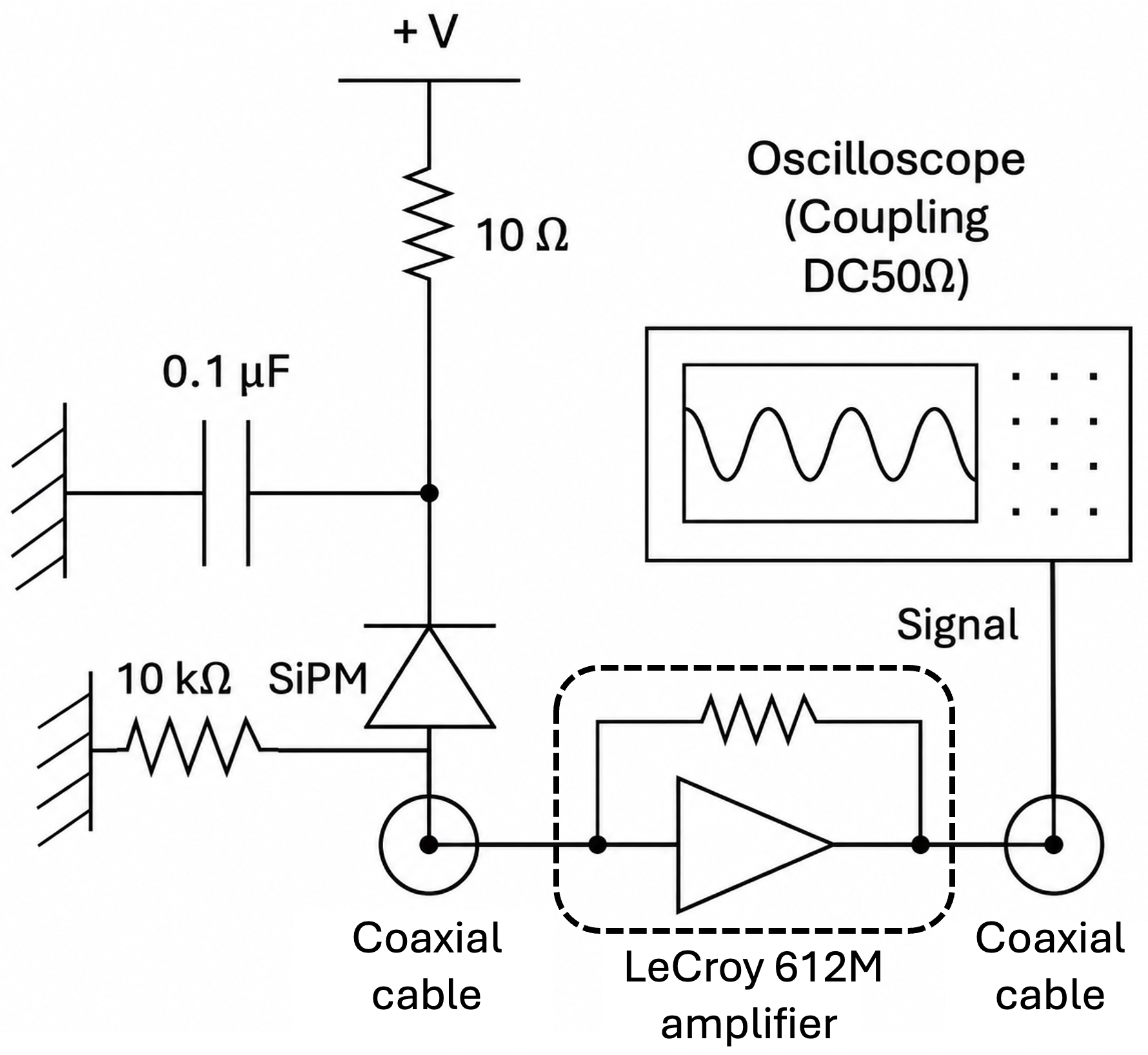}
    \caption{Schematic of the circuit used for the waveform studies.}
    \label{fig:waveform_setup}
\end{figure}

In addition to the current-based DCR measurements, waveform acquisitions were performed on a subset of the irradiated SiPMs after the 2026 campaign to obtain independent DCR estimates and cross-check the current-based results and their underlying assumptions.
The corresponding setup is shown in Figure~\ref{fig:waveform_setup}. The SiPM bias voltage was supplied by a Keithley 2410 source-measure unit~\cite{Keithley:2410} through a $10~\mathrm\Omega$ series resistor, with a $0.1~\upmu$F capacitor connected between the bias node and ground for filtering. The SiPM anode was connected to ground through a $10~\mathrm{k\Omega}$ bleed resistor. The SiPM signal was transmitted through a coaxial cable to a LeCroy 612A fast linear amplifier~\cite{LeCroy:612M}, whose output was connected through a second coaxial cable to a Teledyne LeCroy WaveRunner~8104 digital oscilloscope~\cite{LeCroy:WaveRunner8104}, configured with a $50~\mathrm\Omega$ input impedance.
The resulting measurements enabled independent DCR estimates based on direct pulse counting and the distribution of time intervals between consecutive pulses.
The waveform analysis procedure used to extract the DCR and correlated-noise parameters is described in~detail~in~Section~\ref{sec:waveforms}.

The error bars and uncertainty bands reported throughout this work for the DCR obtained from both dark current and waveform analysis account for the uncertainties in the operating overvoltage arising from the breakdown voltage determination. For the measurements performed on the MON SiPMs at room temperature in ALICE, they also account for possible temperature fluctuations during operation.

\section{Results}
\label{sec:res}

\begin{figure}[!t]
    \centering
    \includegraphics[width=\columnwidth]{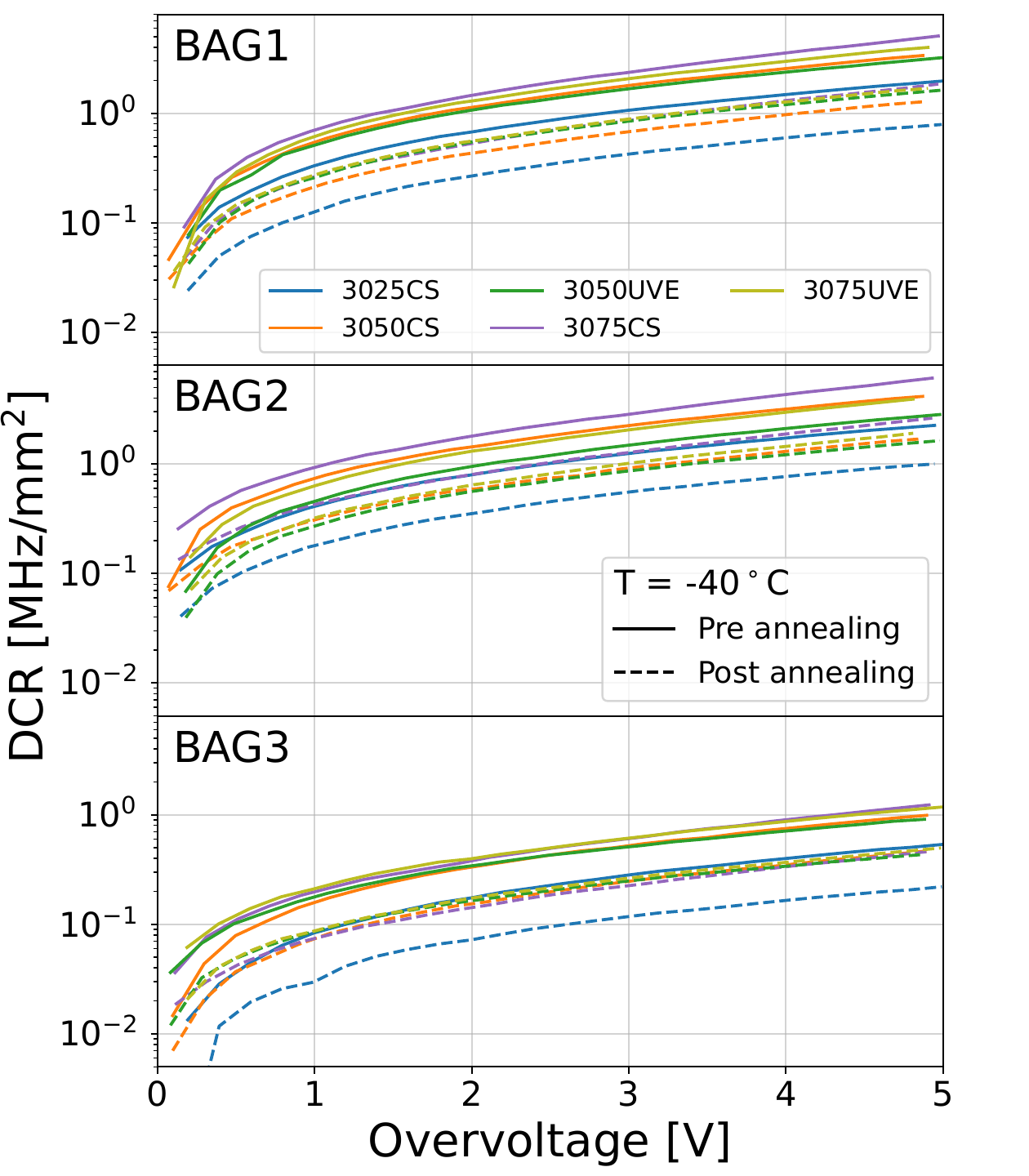}
    \caption{DCR as a function of overvoltage for the SiPMs installed in BAG1 (top panel), BAG2 (middle panel), and BAG3 (bottom panel) during the 2025 irradiation campaign. Measurements were performed at $-40\,^\circ$C before (solid lines) and after (dashed lines) annealing at $80\,^\circ$C for 18 days. Error bars are omitted for better visualization.}
    \label{fig:DCR2025}
\end{figure}

\subsection{2025 irradiation campaign}

For the 2025 campaign, the I--V characteristics were measured in the laboratory immediately after the SiPMs were retrieved from the ALICE experiment, before the annealing treatment, and again after its completion.
Figure~\ref{fig:DCR2025} compares the DCR as a function of overvoltage measured at $-40\,^\circ$C before and after annealing for the 15 SiPMs installed in BAG1, BAG2 and BAG3. A significant reduction of the DCR is observed for all SiPMs over the full overvoltage range. For overvoltages above approximately 2~V, the annealing treatment reduces the DCR to about 40\% or less of its pre-annealing value. 
An additional reduction by a comparable factor is expected to have already occurred through natural room-temperature annealing during the months spent in the ALICE experiment, as confirmed by the continuous monitoring of the MON SiPMs during the 2026 campaign.
Remarkably, a similar recovery fraction is observed for all three sensor groups despite the different accumulated radiation doses. This suggests that the annealing process recovers a nearly constant fraction of radiation-induced damage, largely independent of the integrated fluence within the investigated range.

\begin{figure}
    \centering
    \includegraphics[width=\linewidth]{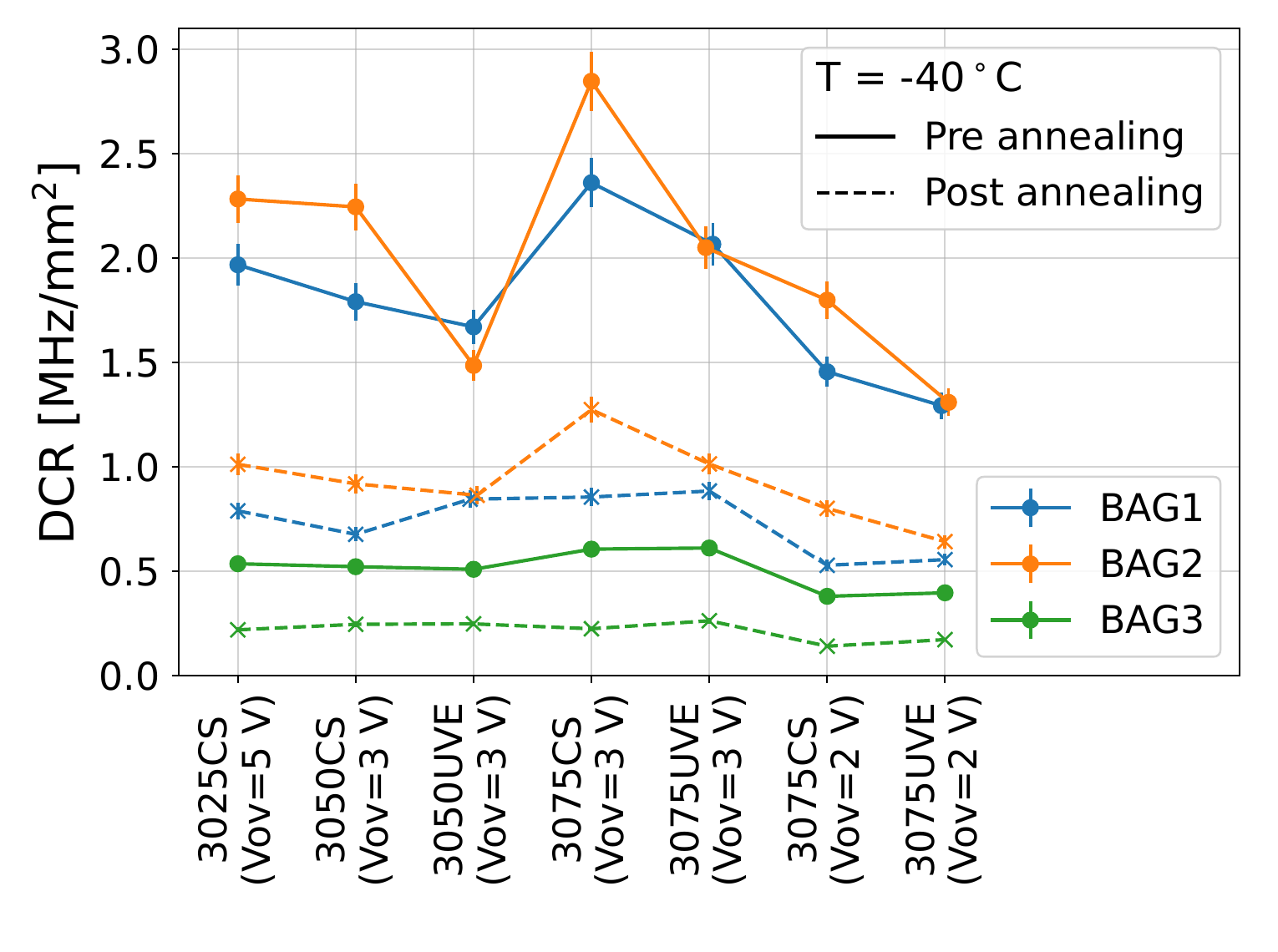}
    \caption{DCR measured at selected overvoltages and at $-40\,^\circ$C for the SiPMs installed in BAG1, BAG2, and BAG3 (distinguished by colour) after the 2025 irradiation campaign, before (circles) and after (crosses) annealing at $80\,^\circ$C for 18 days. Lines are drawn to guide the eye.}
    \label{fig:DCR2025sipm}
\end{figure}

Figure~\ref{fig:DCR2025sipm} compares the DCR measured before and after annealing for the five investigated SiPM types at selected operating overvoltages of 5~V for the 25~$\upmu$m samples, 3~V for the 50~$\upmu$m samples, and 2 and 3~V for the 75~$\upmu$m samples.
Notably, the 75~$\upmu$m SiPMs operated at 2~V exhibit the lowest DCR while providing a PDE comparable to, and a higher gain than, the 50~$\upmu$m ones operated at 3~V. Furthermore, the UVE variants systematically exhibit lower DCR values than their corresponding CS counterparts under comparable operating conditions, suggesting a more favorable response to radiation damage.

\subsection{2026 irradiation campaign}

\begin{figure}[t] 
    \centering 
    \includegraphics[width=\columnwidth]{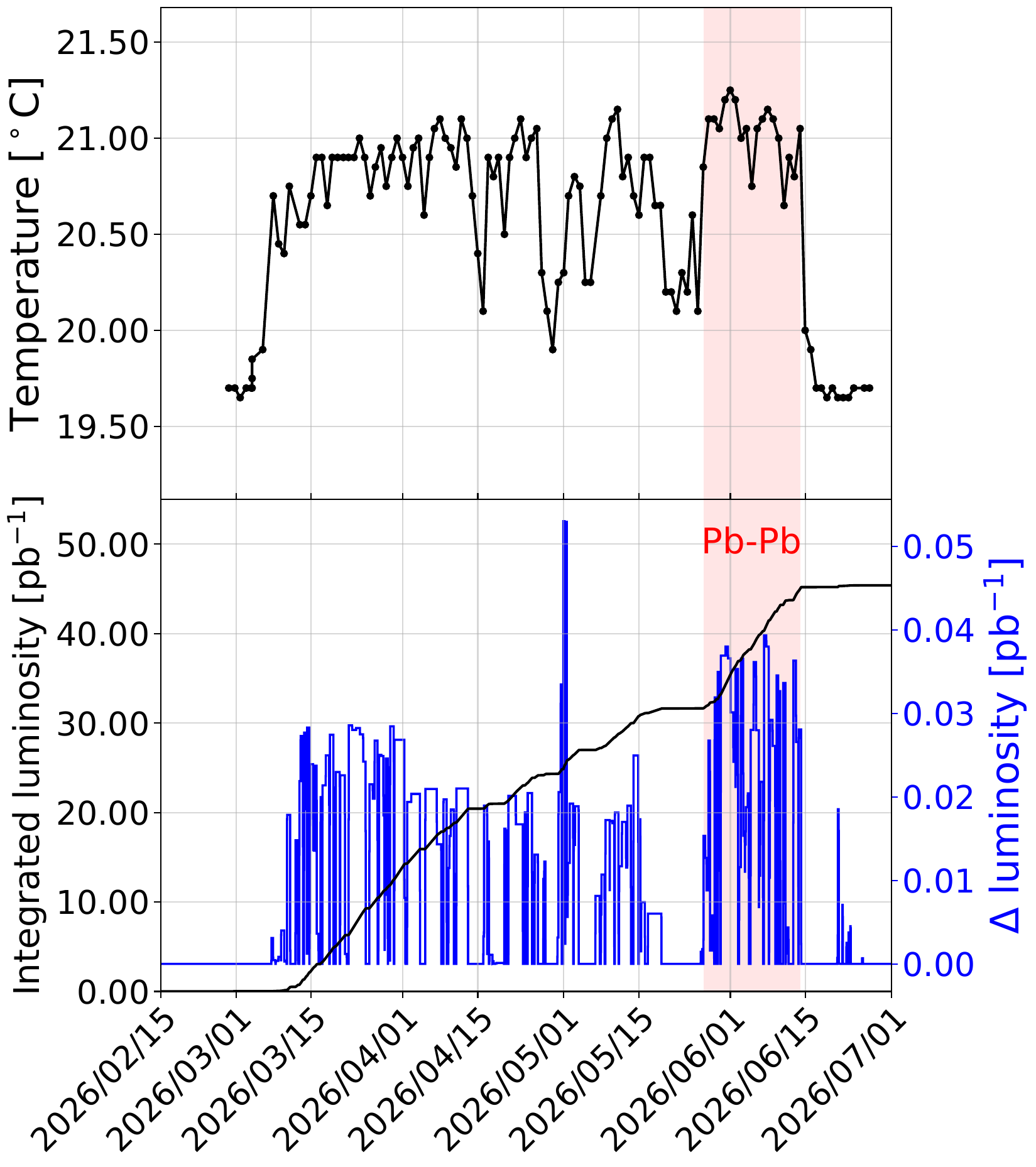} 
    \caption{Operating conditions during the 2026 irradiation campaign. Top panel: average temperature measured in the vicinity of the SiPMs. Bottom panel: integrated luminosity accumulated during LHC operation, including pp and Pb--Pb runs, with the latter converted to an equivalent pp luminosity (left axis). The blue histogram, referred to the right axis, shows the incremental pp-equivalent integrated luminosity delivered  during each LHC fill. The shaded red region indicates the Pb--Pb data-taking period.}
    \label{fig:env2026}
\end{figure}

Figure~\ref{fig:env2026} shows the temperature of the MON SiPMs, monitored by a sensor thermally coupled to the dark box enclosing them (top panel), and the pp-equivalent integrated luminosity accumulated during 2026 (bottom panel).
The measured temperature remained close to its mean value of approximately $20.6^\circ$C throughout the entire campaign, with variations limited to about $1.5\,^\circ$C.
A slight increase is visible during periods of beam operation, whereas lower temperatures are observed during periods without collisions. The integrated luminosity exhibits the expected step-like evolution associated with successive data-taking periods and accelerator stops. The blue histogram, referred to the right axis, shows the luminosity delivered during each LHC fill, highlighting periods of collision activity and intervals without luminosity delivery.

\begin{figure}[!t]
    \centering
    \includegraphics[width=\columnwidth]{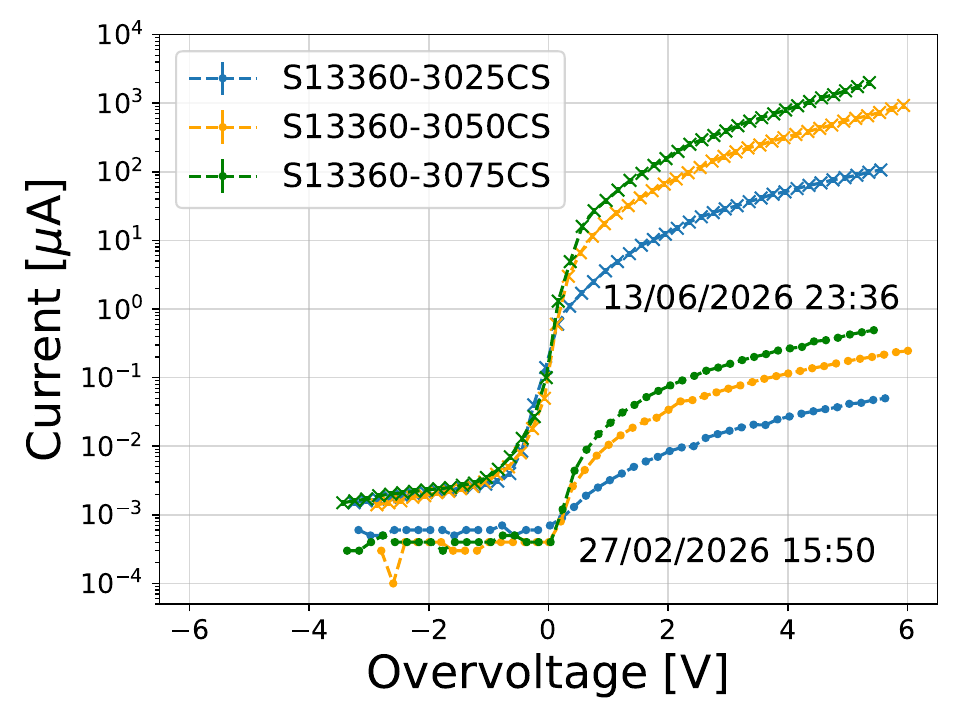}
    \caption{I--V characteristics of the three MON SiPMs measured at room temperature in the ALICE experiment at the beginning of the 2026 campaign and at the end of the Pb--Pb run.}
    \label{fig:IV2026}
\end{figure}

Figure~\ref{fig:IV2026} compares the I--V characteristics of the three MON SiPMs measured at room temperature inside the ALICE experiment at the beginning and at the end of the 2026 irradiation campaign. 
All three MON SiPMs exhibit a substantial increase in reverse current over the irradiation campaign, reaching values approximately three orders of magnitude higher than the initial measurements above breakdown after an accumulated fluence of $2.2\times10^{10}$ 1-MeV n$_\text{eq}$/cm$^2$.

\begin{figure}
    \centering
    \includegraphics[scale=0.5]{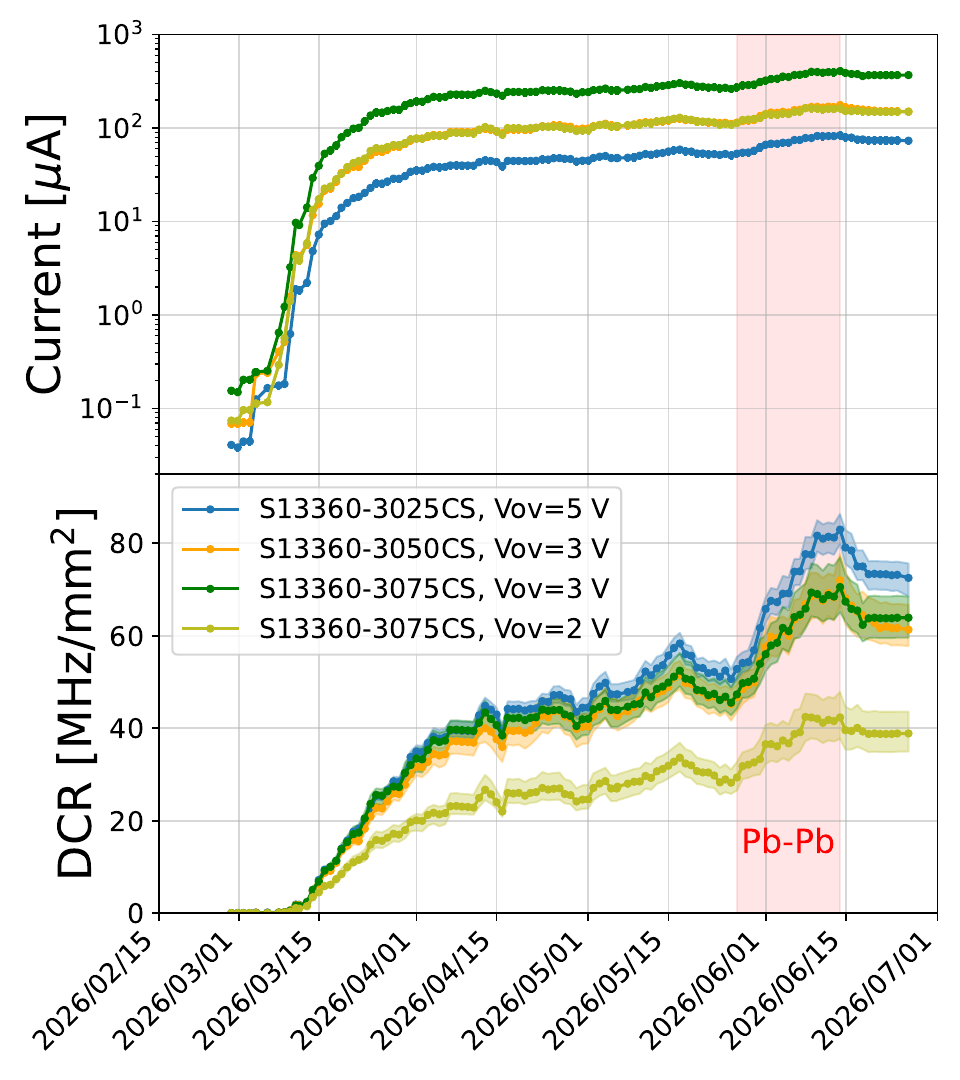}
    \caption{Time evolution of the reverse current (upper panel) and corresponding DCR (lower panel) for the three MON SiPMs measured at room temperature in the ALICE experiment during the 2026 irradiation campaign. Measurements are reported for the S13360-3025CS, 3050CS, and 3075CS SiPMs at overvoltages of 5~V, 3~V, and 2 and 3~V, respectively.}
    \label{fig:CurrDCR}
\end{figure}

Figure~\ref{fig:CurrDCR} shows the time evolution of the reverse current (top panel) and the corresponding DCR (bottom panel) for the three MON SiPMs throughout the 2026 irradiation campaign.
The measurements refer to the S13360-3025CS, 3050CS, and 3075CS SiPMs, operated at overvoltages of 5~V, 3~V, and both 2 and 3~V, respectively.
For all SiPMs, the reverse current and DCR closely track the irradiation history. A rapid increase in both reverse current and DCR is observed during the initial pp running period, while periods of reduced luminosity delivery and periods without collisions are accompanied by a decrease in these quantities, suggesting that room-temperature annealing partially reverses the accumulated radiation damage. A gradual decrease is observed toward the end of the pp run, before the DCR increases again during the subsequent Pb--Pb data-taking period, followed by a further decrease after the end of the Pb--Pb run.

The S13360-3075CS SiPM operated at 2~V overvoltage exhibits the lowest DCR among all the investigated operating conditions. Conversely, the S13360-3025CS exhibits the highest DCR, despite providing the lowest PDE and gain, as reported in Table~\ref{tab:sipm}. Compared to the S13360-3050CS operated at 3~V, the S13360-3075CS at 2~V combines a lower DCR with comparable PDE and higher gain. This makes the larger-SPAD SiPM operated at reduced overvoltage a promising option for the ALICE~3 RICH detector, where the single-photon sensitivity must be maintained while limiting the DCR.

The measurements shown in Figure~\ref{fig:CurrDCR} extend for approximately 12 days beyond the end of the Pb--Pb data-taking period.
During this period, a clear reduction in both reverse current and DCR is observed for all three MON SiPMs, highlighting the effect of room-temperature annealing. 
However, the observed DCR evolution may also be influenced by the ambient temperature variations shown in Figure~\ref{fig:env2026}. During the same period, the temperature decreased by approximately $1.4,^\circ$C, coinciding with the shutdown of nearby ALICE subsystems. Assuming a DCR-halving temperature of $10.5,^\circ$C, this variation could introduce an additional DCR reduction of up to approximately 10\%. The observed decrease therefore reflects the combined contributions of room-temperature annealing and temperature variations.

\subsubsection{Post-irradiation cooling and annealing}
\label{sec:post_irrad26}

\begin{figure}[t]
    \centering
    \includegraphics[width=\columnwidth]{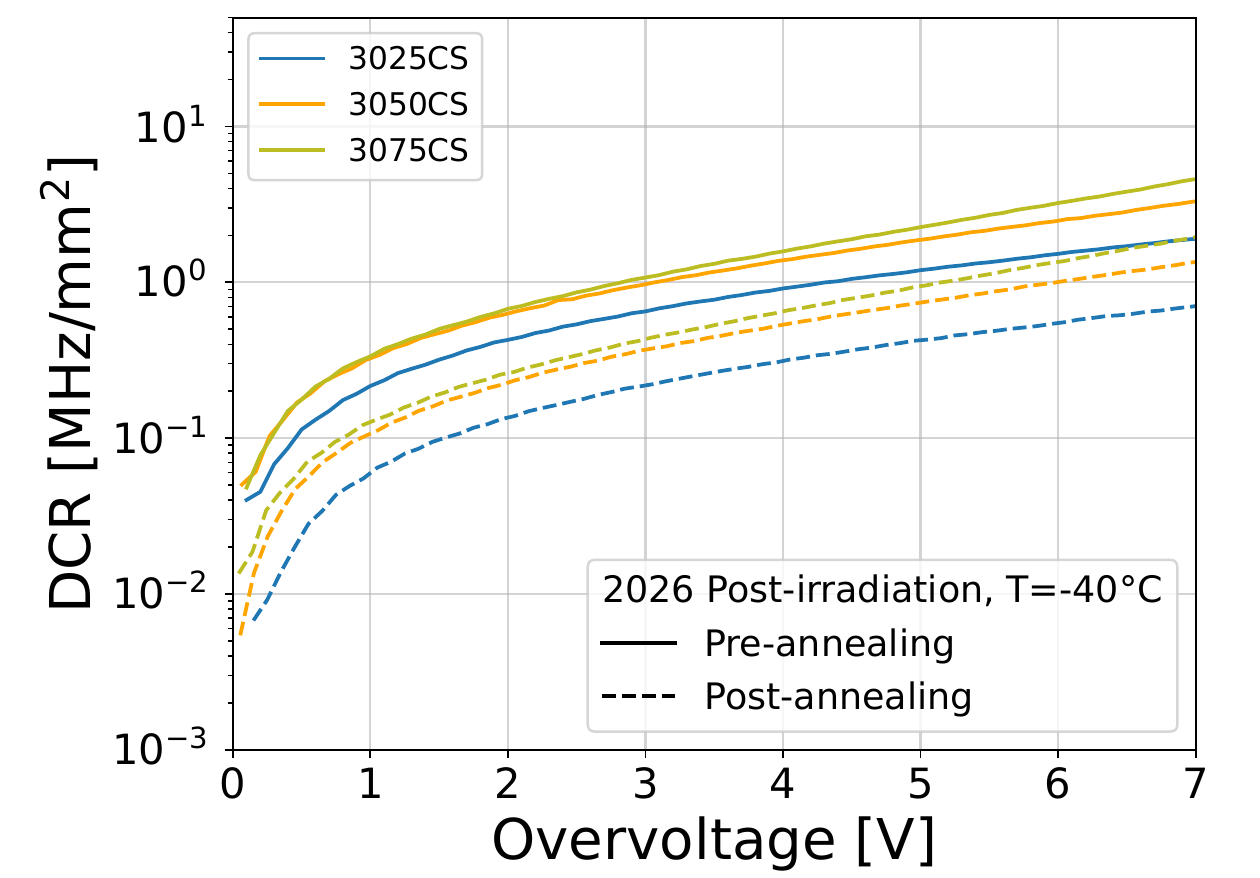}
    \caption{DCR as a function of overvoltage for the three MON SiPMs measured at $-40\,^\circ$C after the 2026 irradiation campaign, before (solid lines) and after (dashed lines) annealing at $80\,^\circ$C for 18 days. Error bars are omitted for better visualization.}
    \label{fig:DCRAnnealing}
\end{figure}

As in the 2025 campaign, the I--V characteristics were measured in the laboratory immediately after the SiPMs were retrieved from the ALICE experiment at the end of the 2026 irradiation campaign, before the annealing treatment, and again after its completion.
Figure~\ref{fig:DCRAnnealing} compares the DCR measured at $-40\,^\circ$C before and after annealing for the three MON SiPMs. 
A significant reduction of the DCR is observed for all samples over the full overvoltage range, with post-annealing values reaching approximately 40\% or less of their pre-annealing levels, confirming for the continuously biased MON SiPMs the results obtained for the unbiased SiPMs of the 2025 campaign.

\begin{figure}[t]
    \centering
    \includegraphics[width=\columnwidth]{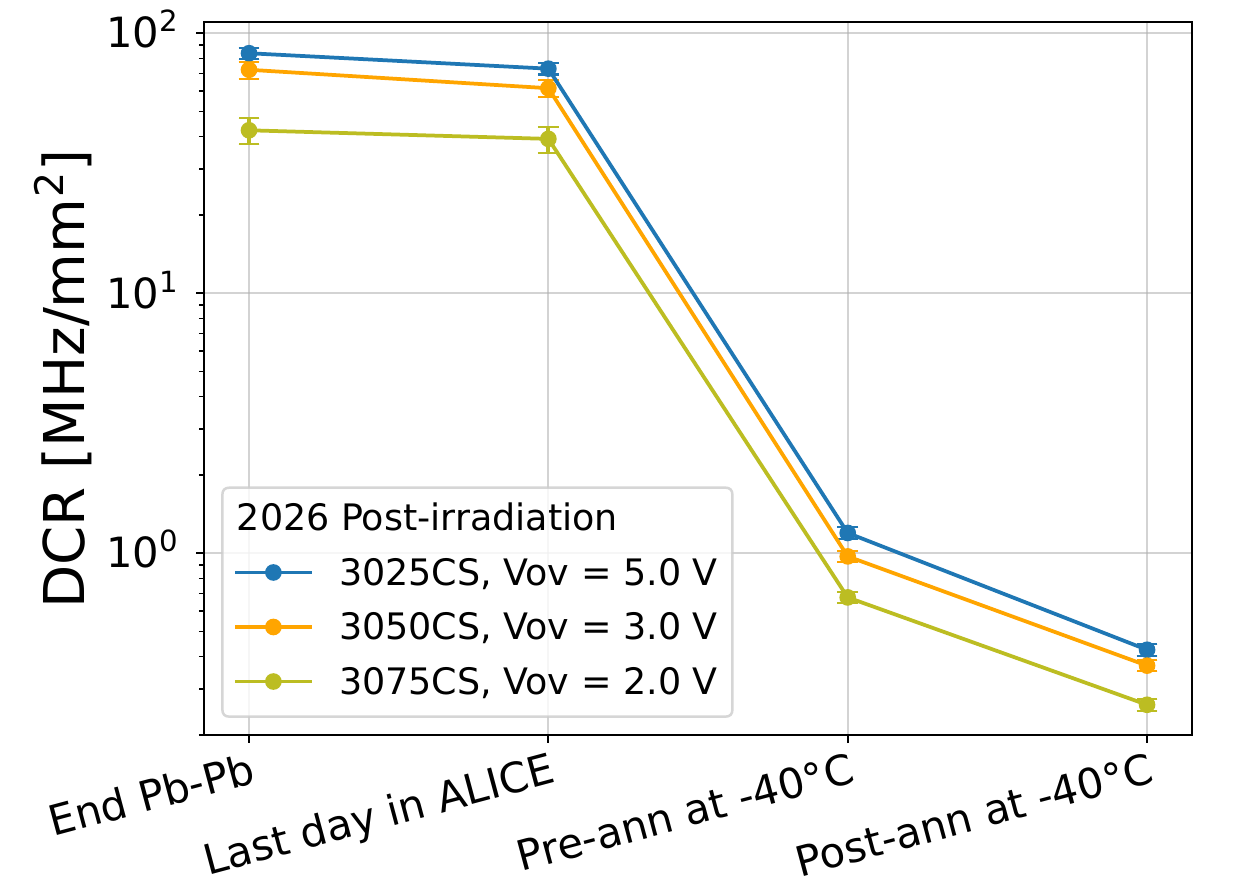}
    \caption{DCR of the three MON SiPMs measured at room temperature at the end of the 2026 Pb--Pb run and on the last day in the ALICE experiment (about $19.6\,^\circ$C), after retrieval and characterization at $-40\,^\circ$C before annealing, and after annealing at $80\,^\circ$C for 18 days, again measured at $-40\,^\circ$C.}
    \label{fig:DCRComparison}
\end{figure}

Figure~\ref{fig:DCRComparison} summarizes the evolution of the DCR for the three MON SiPMs through successive stages of the 2026 campaign and the subsequent characterization. The measurements include those performed at the end of the Pb--Pb run and on the last day in the ALICE experiment at room temperature, followed by the laboratory measurements at $-40\,^\circ$C before and after the dedicated annealing treatment. A decrease in DCR is already observed between the end of the Pb--Pb run and the last day in the cavern, consistent with the expected natural annealing at room temperature. The subsequent measurements at $-40\,^\circ$C demonstrate the strong decrease of the DCR achieved through cooling, while the additional reduction following the treatment at $80\,^\circ$C confirms the effectiveness of high-temperature annealing in recovering part of the accumulated radiation damage.

\begin{figure}[!t]
    \centering
    \includegraphics[width=\columnwidth]{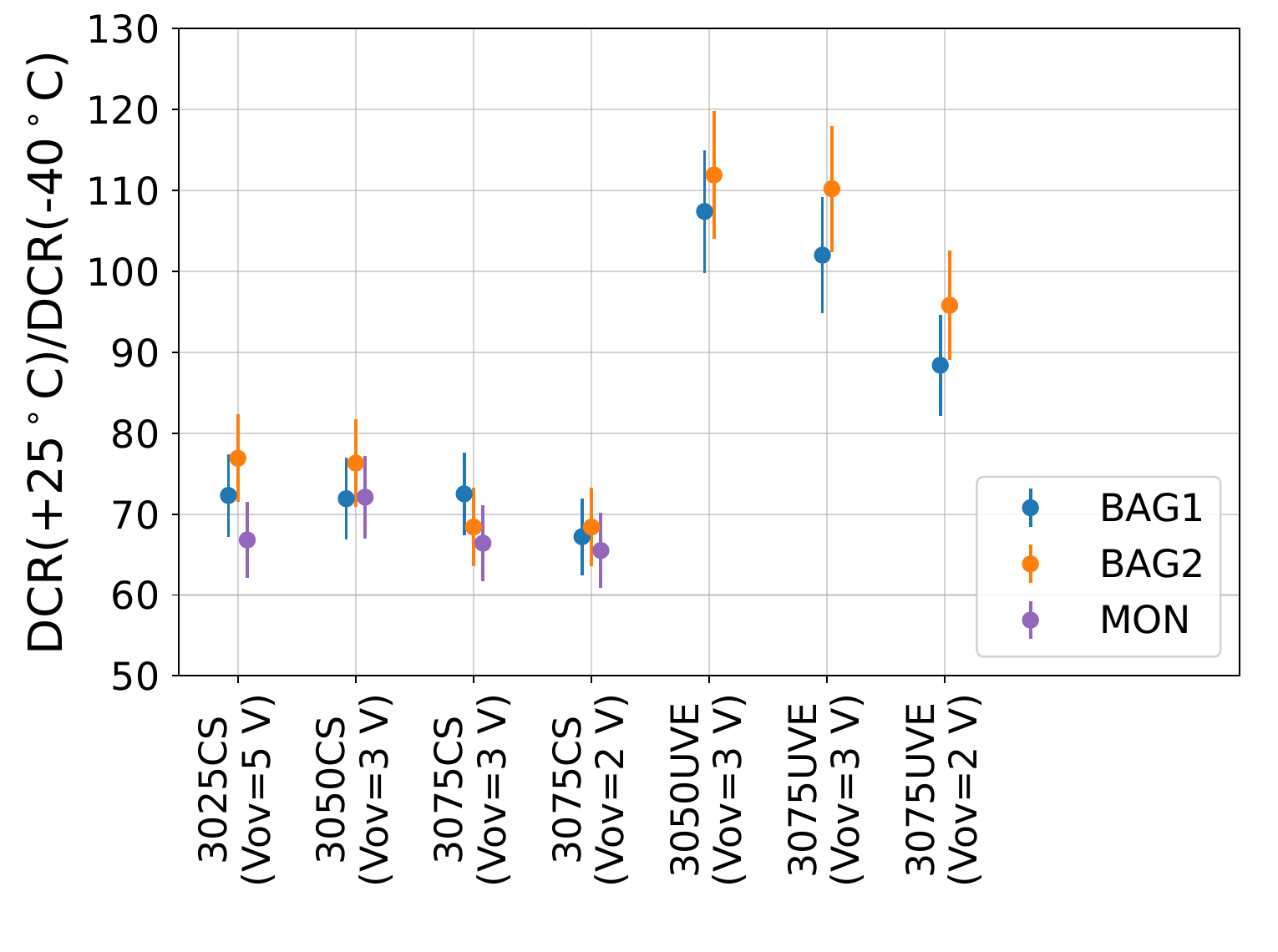}
    \caption{Ratio of the DCR measured at $+25\,^\circ$C and $-40\,^\circ$C for the investigated SiPMs after the 2026 irradiation campaign, before annealing, at selected overvoltages. The measurements include the MON SiPMs and the BAG1 and BAG2 SiPMs reinstalled following the 2025 campaign. The error bars are obtained by propagating the uncertainties on the individual DCR measurements, assuming them to be uncorrelated.}
    \label{fig:DCRHotColdRatio2026}
\end{figure}

The temperature dependence of the DCR was further investigated for the three MON SiPMs and the other SiPMs exposed during both the 2025 and 2026 irradiation campaigns. Figure~\ref{fig:DCRHotColdRatio2026} shows the ratio between the DCR measured at $+25\,^\circ$C and at $-40\,^\circ$C after the 2026 irradiation campaign and before annealing. 
The DCR ratio shows only a weak dependence on the accumulated radiation exposure, with values of approximately 65--80 for the CS SiPMs and 90--115 for the UVE variants, corresponding to DCR-halving temperatures of about $10.5\,^\circ$C and $9.7\,^\circ$C, respectively. 
Notably, the UVE SiPMs exhibit a more pronounced temperature dependence than the corresponding CS devices, resulting in a stronger reduction of the DCR when cooled from $+25\,^\circ$C to $-40\,^\circ$C.

\subsection{Summary of the 2025--2026 irradiation campaigns}
\label{sec:comparison25_26}

\begin{figure}[!t]
    \centering
    \includegraphics[width=\columnwidth]{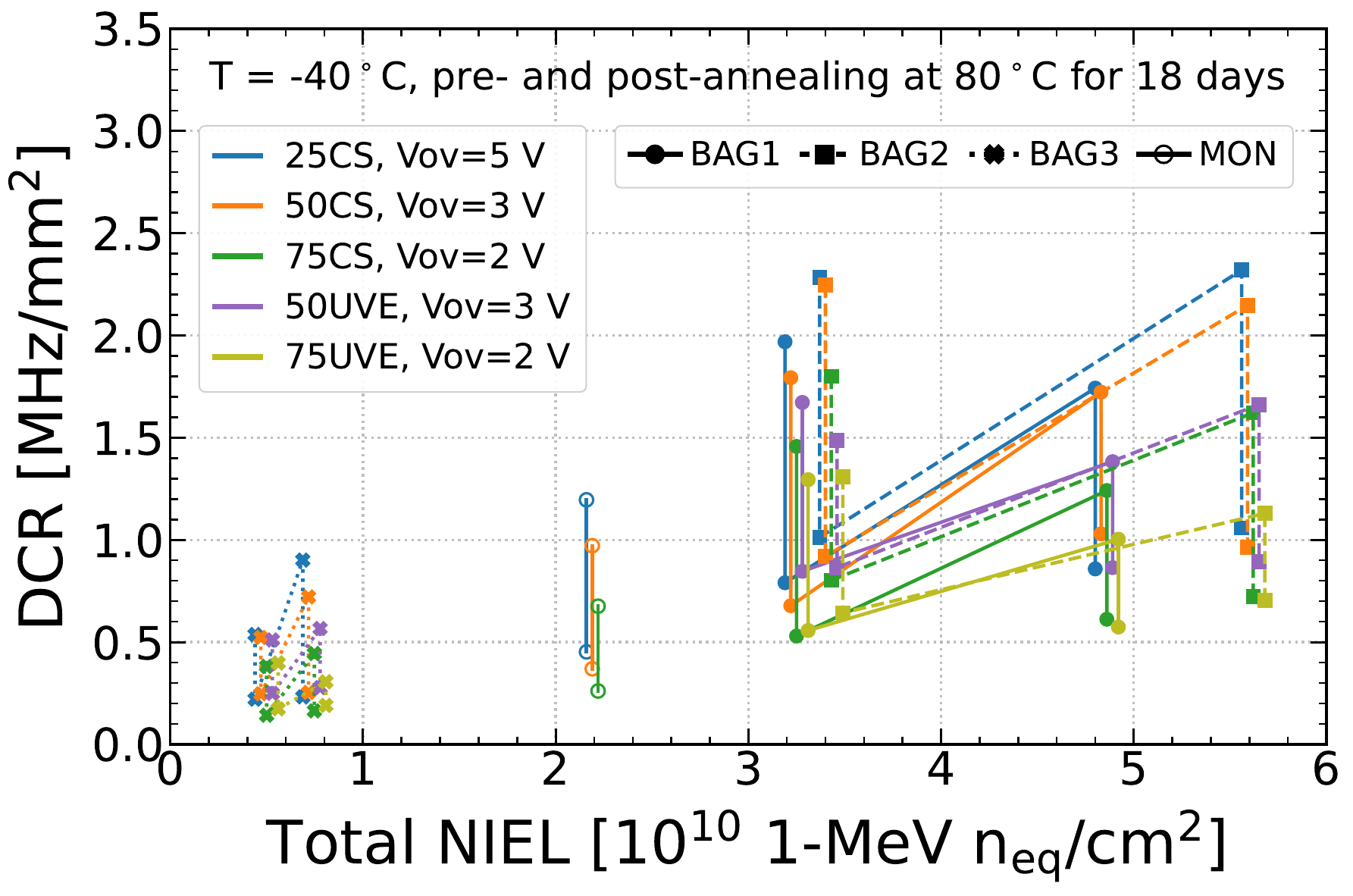}
    \includegraphics[width=\columnwidth]{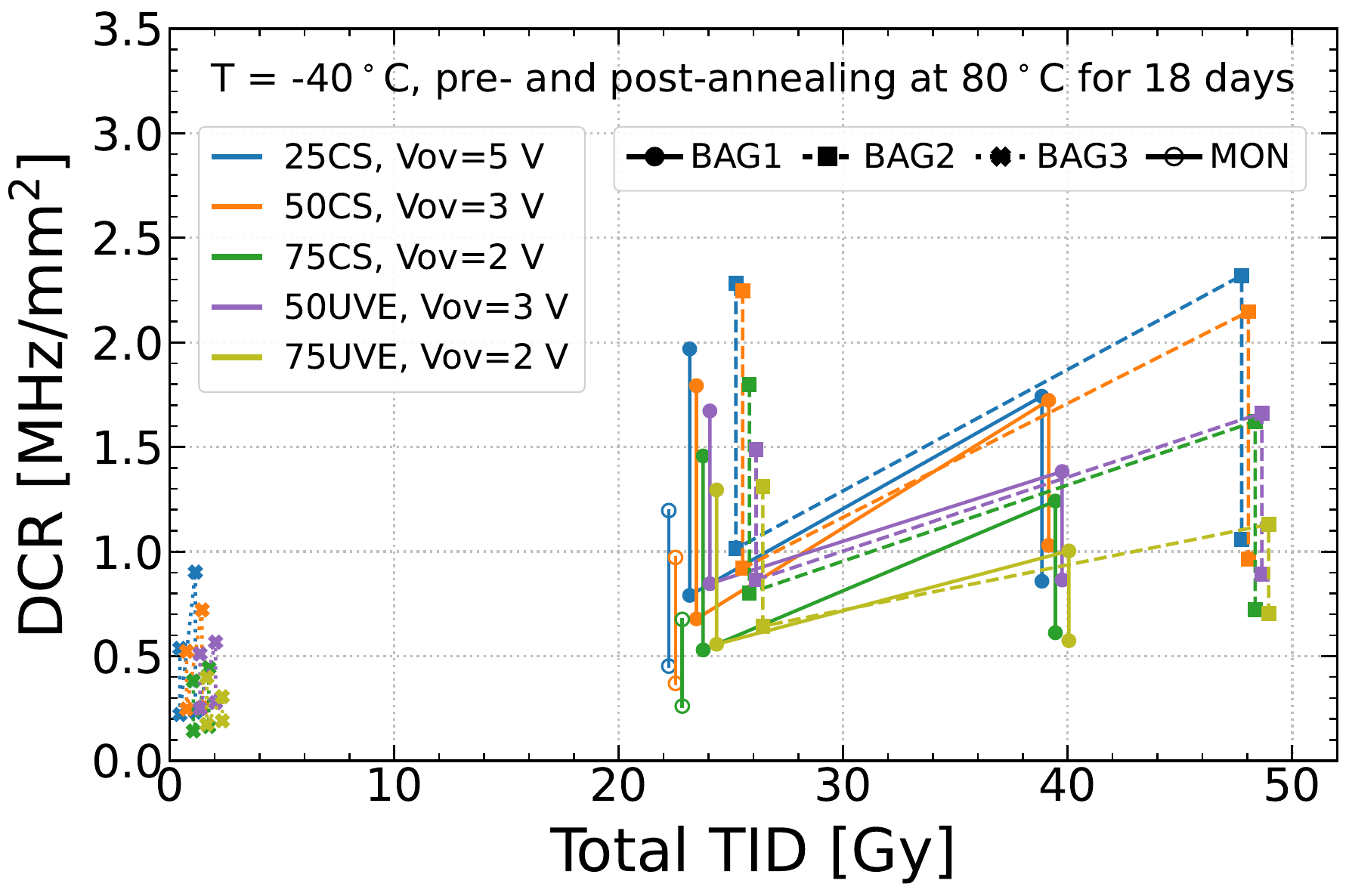}
    \caption{DCR measured at $-40\,^\circ$C as a function of the accumulated 1-MeV neutron-equivalent fluence (top panel) and total ionizing dose (bottom panel) for the 18 SiPMs exposed during the 2025 and 2026 irradiation campaigns. Different colours identify the SiPM types, while lines connect successive measurements of the same device, following the sequence: pre-annealing (2025) $\rightarrow$ post-annealing (2025) $\rightarrow$ pre-annealing (2026) $\rightarrow$ post-annealing (2026). For the MON SiPMs, only the 2026 measurements are included. For visualization purposes, the small pre-irradiation DCR values, close to zero, are not shown, error bars are omitted and some data points have been slightly shifted horizontally to reduce marker overlap.}
    \label{fig:Summary}
\end{figure}

Figure~\ref{fig:Summary} summarizes the DCR measurements obtained during the 2025 and 2026 irradiation campaigns as a function of the entire radiation exposure. The top panel shows the DCR measured at $-40\,^\circ$C as a function of the accumulated NIEL, while the bottom panel reports the corresponding values as a function of TID. Results are reported for all 18 investigated BAG1, BAG2, BAG3, and MON SiPMs. For each irradiation campaign, measurements performed before and after annealing at $80\,^\circ$C for 18 days are included, with lines indicating the successive stages of irradiation and recovery.
For visualization purposes, the initial DCR values of all SiPMs, close to zero before irradiation, are omitted.

As discussed in the previous sections, the DCR increases with the amount of radiation load, while the annealing treatments provide a significant recovery, with similar relative reductions observed across different sensor locations and radiation levels. Together with the room-temperature annealing observed during the 2026 campaign, these results provide a useful insight for radiation-damage recovery models. They also support the operating strategy envisaged for the ALICE~3 RICH photon detection system, combining low-temperature operation down to $-40\,^\circ$C during data taking with dedicated high-temperature annealing cycles up to about $80\,^\circ$C during periods without data taking, including machine development periods, technical stops and long shutdowns.

\subsection{Waveform analysis}
\label{sec:waveforms}

As a complementary measurement to the determination of the DCR from the reverse current, a waveform analysis was performed on four of the UVE SiPMs, namely the BAG1 and BAG2 S13360-3050UVE and 3075UVE SiPMs. Measurements were performed after the 2026 irradiation campaign and before annealing, in dark conditions at $-40\,^\circ$C and at overvoltages of 2, 3 and 4~V. This approach provides a direct measurement of the DCR, independently of the gain and excess-charge-factor assumptions entering Eq.~(\ref{eq:DCR}), and allows the contribution of correlated crosstalk to be investigated.

\begin{figure}[!t]
    \centering
    \includegraphics[width=\columnwidth]{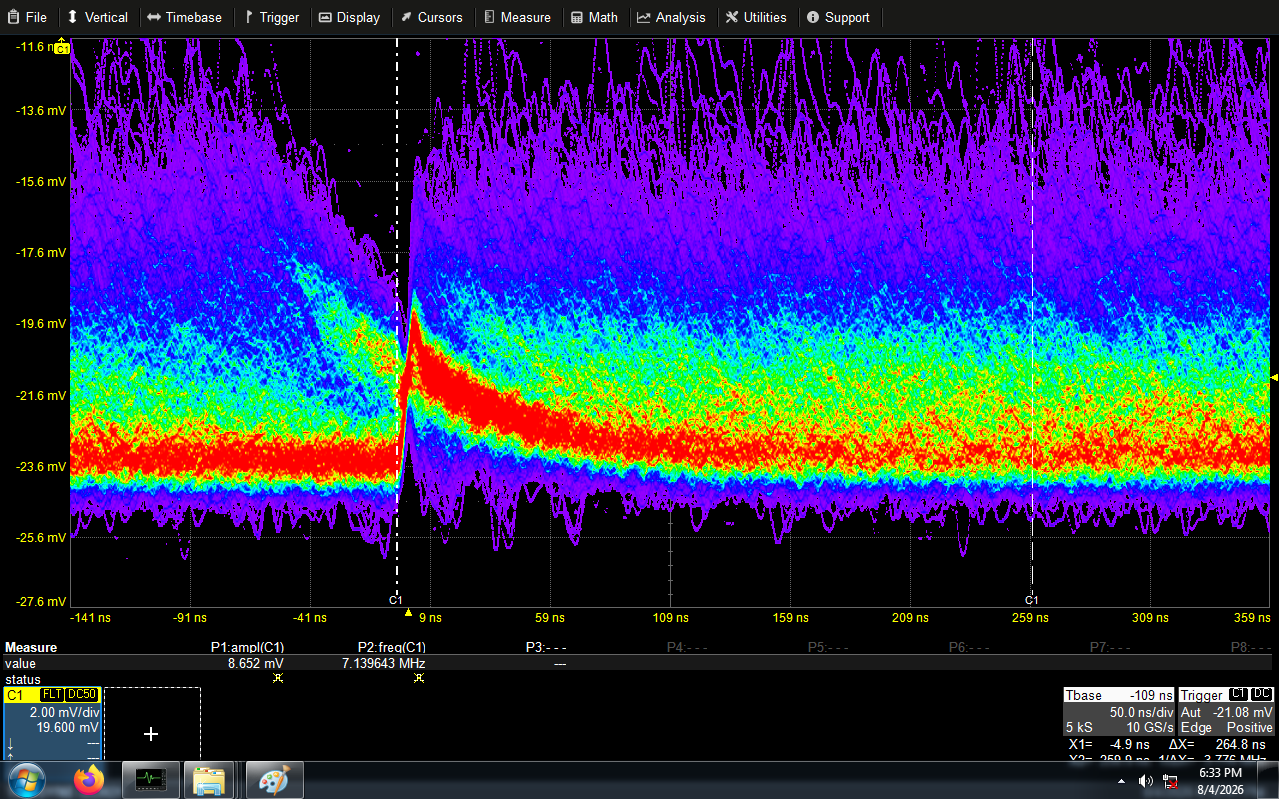}
    \caption{Persistence-mode display of waveforms recorded in dark conditions for the BAG2 S13360-3050UVE SiPM operated at $-40\,^\circ$C and 3~V overvoltage, after the 2026 irradiation campaign and before annealing.}
    \label{fig:waveform_persistence}
\end{figure}

All waveform measurements presented below were performed by triggering on individual dark pulses and recording the signal over a $10~\upmu$s acquisition window.
Figure~\ref{fig:waveform_persistence} shows a zoomed-in persistence-mode display of some of the waveforms recorded for the BAG2 S13360-3050UVE SiPM at $-40\,^\circ$C and 3~V overvoltage, after the 2026 irradiation campaign and before annealing.
In the presence of partially overlapping pulses, a conventional peak search in the voltage waveform is insufficient, since a subsequent avalanche can occur before the preceding signal has returned to baseline.

\begin{figure*}[!t]
    \centering
    \includegraphics[width=\textwidth]{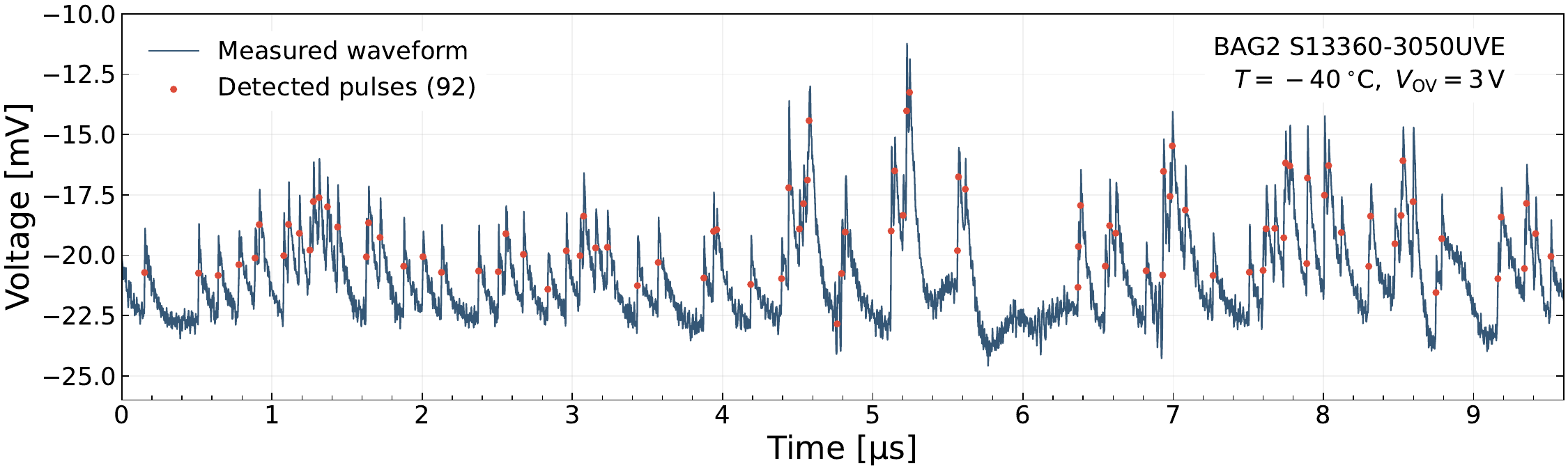}
    \caption{Example of a waveform recorded in dark conditions with the BAG2 S13360-3050UVE SiPM, operated at $-40\,^\circ$C and 3~V overvoltage, after the 2026 irradiation campaign and before annealing. The red markers indicate the identified pulses.}
    \label{fig:WFBAG2}
\end{figure*}

The recorded waveforms were analyzed by identifying the onset of each avalanche.
First, the signal was smoothed with a narrow Gaussian filter ($\sigma=0.30$~ns) to suppress high-frequency noise while preserving the fast leading edge. The derivative of the smoothed waveform was then calculated and local maxima of the derivative were selected as candidate pulse onsets.
The derivative noise was estimated from its median absolute deviation. The signal selection thresholds were calibrated separately for each SiPM and overvoltage using well-isolated pulses. In particular, the characteristic single-photoelectron (SPE) rise was estimated from the voltage variation around the leading edge, together with a data-driven separation between noise fluctuations and signal candidates.
A candidate was retained when its derivative exceeded the noise-dependent threshold and its voltage rise was compatible with a SiPM discharge. An additional requirement on the persistence of the signal, evaluated from the average amplitudes before and after each candidate, was imposed to reject spurious pulses associated with electronic noise or signal oscillations. 
The minimum separation between reconstructed events was set to 1.5~ns.
An example of the pulse identification is shown in Figure~\ref{fig:WFBAG2} for the BAG2 S13360-3050UVE SiPM operated at $-40\,^\circ$C and 3~V overvoltage, after the 2026 irradiation campaign and before annealing.

Two complementary estimators of the dark-pulse rate were obtained from the reconstructed events. The first is based on the total number of accepted pulses in the recorded waveform windows:
\begin{equation}
    \mathrm{DCR}_{\rm count}=\frac{\sum_i N_i}{\sum_i T_i},
    \label{eq:waveform_DCR_count}
\end{equation}
where $N_i$ is the number of reconstructed pulses in the $i$-th waveform and $T_i$ is its duration. 
The measured pulse counts were corrected for the pulse-detection efficiency, determined through a data-driven procedure in which simulated pulses were injected into the recorded waveforms and their reconstruction probability evaluated.

The second estimator uses the distribution of time differences $\Delta t=t_{j+1}-t_j$ between consecutive pulses identified within the same waveform. Assuming statistically independent primary dark avalanches, their inter-arrival times follow an exponential probability density function:
\begin{equation}
p(\Delta t)=\frac{1}{\tau} e^{-\Delta t/\tau}.
\end{equation}
However, short intervals are also expected to contain afterpulsing and delayed optical-crosstalk contributions, as well as effects associated with the finite pulse separation. The DCR was therefore evaluated from an exponential fit restricted to the long-delay tail~\cite{Otte2017SiPM}. The fit yields the characteristic time $\tau$, and the resulting DCR estimate is calculated as:
\begin{equation}
    \mathrm{DCR}_{\Delta t}=\frac{1}{\tau}.
    \label{eq:waveform_DCR_dt}
\end{equation}

\begin{figure}[!t]
    \centering
    \includegraphics[width=\columnwidth]{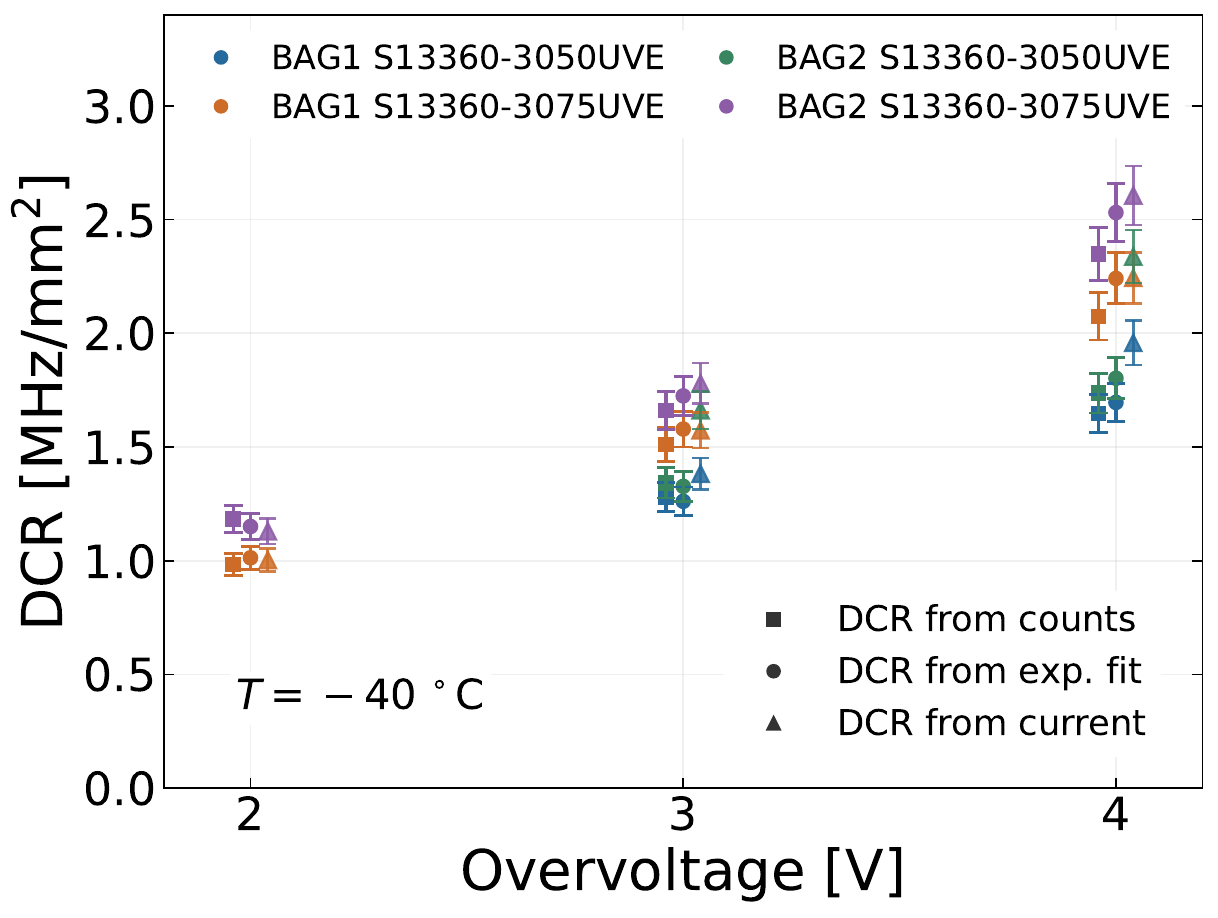}
    \caption{DCR of the BAG1 and BAG2 S13360-3050UVE and S13360-3075UVE SiPMs as a function of the overvoltage, determined from waveform analysis at $-40\,^\circ$C after the 2026 irradiation campaign and before annealing. The values obtained by directly counting the reconstructed pulses, fitting an exponential function to the long-delay tail of the time distribution between consecutive pulses, and extracting the DCR from the measured dark current are reported. The points corresponding to the same overvoltage are slightly displaced horizontally for visualization purposes.}
\label{fig:DCR_counts_vs_fit_vs_currentBAG2}
\end{figure}

Figure~\ref{fig:DCR_counts_vs_fit_vs_currentBAG2} compares the DCR values obtained from waveform analysis using direct pulse counting and the $\Delta t$ method with those derived from the measured dark current for the BAG1 and BAG2 S13360-3050UVE and S13360-3075UVE SiPMs.
The three methods provide results consistent within the uncertainties over the investigated overvoltage range, except for the BAG2 S13360-3050UVE at 4~V.
The DCR derived from the dark current is slightly higher than that obtained from pulse analysis at overvoltages of 3 and 4~V. This is consistent with the assumption of $\mathrm{ECF}=1$ in Eq.~(\ref{eq:DCR}), which neglects the contribution of correlated pulses, particularly at higher overvoltages where the crosstalk probability increases.

\begin{figure}[!t]
    \centering
    \includegraphics[width=\columnwidth]{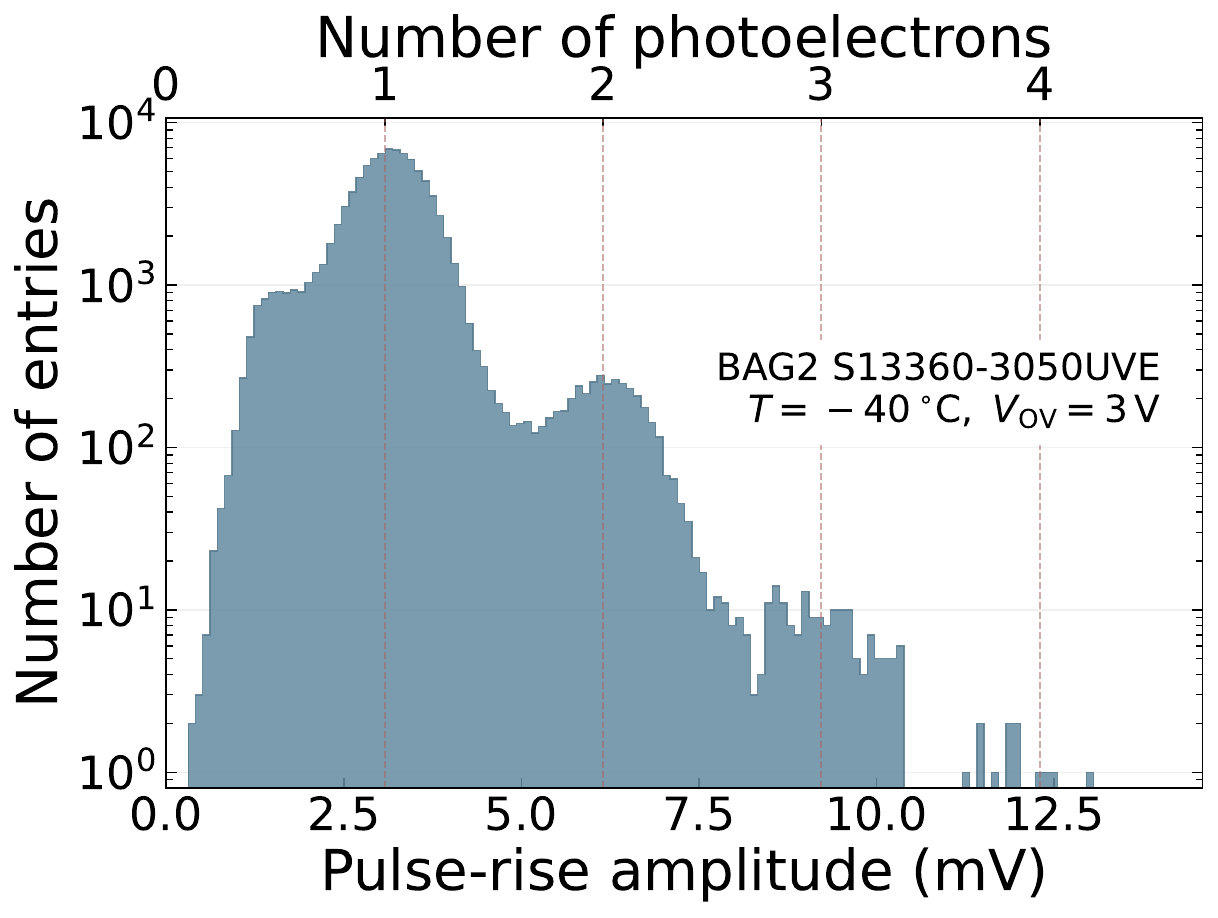}
   \caption{Distribution of the reconstructed pulse-rise amplitudes for the BAG2 S13360-3050UVE SiPM, operated at $-40\,^\circ$C and 3~V overvoltage after the 2026 irradiation campaign and before annealing. The lower horizontal axis shows the pulse-rise amplitude, while the upper axis expresses it in units of the calibrated SPE amplitude.}
    \label{fig:amplitude_spectrum_BAG2}
\end{figure}

The reconstructed pulse-rise amplitudes were also used to investigate the contribution of crosstalk.
For each pulse, the amplitude was normalized to the characteristic SPE amplitude determined for the same SiPM and overvoltage, providing a proxy for the number of photoelectrons.
Figure~\ref{fig:amplitude_spectrum_BAG2} shows the resulting distribution for the same BAG2 S13360-3050UVE SiPM at $-40\,^\circ$C and 3~V overvoltage in dark conditions. The expected dominant peak corresponding to the SPE response is observed, together with smaller contributions at amplitudes corresponding to two or more SPEs, consistent with the occurrence of nearly simultaneous avalanches in multiple SPADs.
The shoulder below the SPE peak is associated with reduced-amplitude signals arising from afterpulsing occurring before complete SPAD recovery, as well as selected pulses associated with electronic noise and baseline fluctuations.

A pulse-rise-amplitude-based proxy for the prompt optical-crosstalk probability was evaluated as the ratio of the number of pulses with amplitudes exceeding 1.5 SPE to the total number of pulses with amplitudes exceeding 0.5 SPE~\cite{Acerbi2026DarkSide}:

\begin{equation}
    P_{\rm CT}(V_{\rm OV})=
    \frac{N\!\left(a>1.5\right)}
         {N\!\left(a>0.5\right)},
    \qquad
    a\equiv\frac{A_{\rm pulse}}{A_{\rm SPE}},
    \label{eq:CT_amplitude_proxy}
\end{equation}
where $A_{\rm pulse}$ and $A_{\rm SPE}$ are the reconstructed pulse-rise amplitude and the SPE rise amplitude, respectively.

\begin{figure}[!t]
    \centering
    \includegraphics[width=\columnwidth]{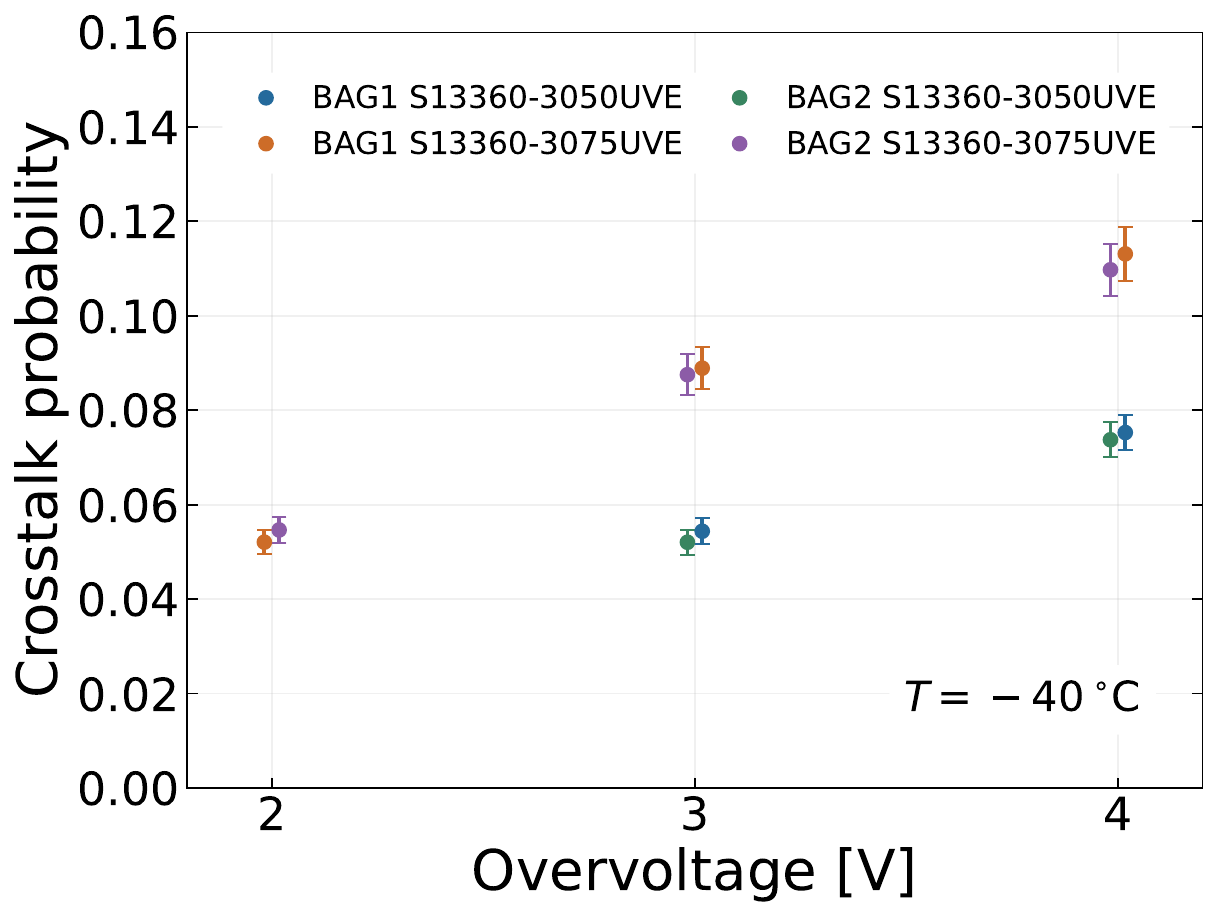}
    \caption{Crosstalk probability $P_{\rm CT}$ as a function of the overvoltage for the BAG1 and BAG2 S13360-3050UVE and S13360-3075UVE SiPMs, determined from waveform analysis at $-40\,^\circ$C after the 2026 irradiation campaign and before annealing. The points corresponding to the same overvoltage are slightly displaced horizontally for visualization purposes.}
    \label{fig:CT_UVE_waveforms}
\end{figure}

Figure~\ref{fig:CT_UVE_waveforms} shows its dependence on overvoltage for the four investigated UVE SiPMs. The crosstalk probability increases with overvoltage for all samples, with no significant differences observed between the corresponding SiPMs in BAG1 and BAG2 despite their different accumulated NIEL and TID, as expected~\cite{Merzi:2024SiPM}. Even for the most heavily irradiated SiPMs, the measured values exceed the nominal optical-crosstalk probabilities reported by the manufacturer for non-irradiated samples by no more than 1--2\%. Notably, the $75~\upmu$m SiPMs operated at 2~V overvoltage exhibit crosstalk probabilities of about 5\%, comparable to those of the $50~\upmu$m ones at 3~V, highlighting the advantage of the larger SPAD pitch when operated at lower overvoltage, without an additional penalty in terms of prompt crosstalk.

\section{Annealing model}
\label{sec:model}

The measurements presented in the previous section provide evidence of both room-temperature and high-temperature annealing of radiation-induced defects in SiPMs. To quantify these effects and describe the evolution of radiation-induced damage over time, the experimental results are interpreted using a phenomenological ageing model that accounts for both damage build-up and annealing. Under the NIEL scaling hypothesis, the radiation-induced increase in reverse current is proportional to the accumulated 1-MeV neutron-equivalent fluence
\begin{equation} \Delta I = \alpha \, V \, \Phi, 
\label{eq:niel} 
\end{equation} 
where $V$ is the depleted silicon volume, $\Phi$ is the accumulated neutron-equivalent fluence, and $\alpha$ is the current-related damage factor ~\cite{Moll:2002tn}. Since the DCR is proportional to the reverse current, the same linear scaling with $\Phi$ is expected for the DCR.

Radiation exposure results in multiple defect populations in the silicon bulk, each characterized by distinct annealing activation energies and recovery timescales. The evolution of the reverse current and DCR can therefore be described as the superposition of several annealing processes with different characteristic time constants. A widely used parameterization proposed by Moll~\cite{Moll:1999kvv2,Moll:2002tn} expresses the time evolution of the current-related damage factor $\alpha$ as the sum of an exponential and a logarithmic contribution, with the exponential temperature-dependent time constant following an Arrhenius law

\begin{equation}
\frac{1}{\tau(T)} = k_0 \, e^{-E_A/k_B T}, 
\label{eq:arrhenius}
\end{equation}
where $T$ is the temperature, $k_0=(1.2^{+5.3}_{-1.0})\times10^{13}~\mathrm{s^{-1}}$ is a frequency factor, $E_A=(1.11\pm0.05)$~eV is the activation energy, and $k_B$ is the Boltzmann constant. The temperature dependence of $\tau(T)$ implies that recovery processes requiring weeks or months at room temperature can occur on much shorter timescales at high temperatures.

Experimental studies of irradiated SiPMs have often described the annealing response at a given temperature $T$ using a single exponential parameterization~\cite{Cordelli:2018kgh,Qiang:2012zh,Huang:2025njv}
\begin{equation} 
\mathrm{DCR}(t, T) = b(T)\,e^{-t/\tau(T)} + c(T), 
\end{equation}
where $b(T)$ is the recoverable contribution to the radiation-induced DCR, $c(T)$ is the residual contribution remaining after long annealing times ($\text{DCR}_{\infty}$), and $\tau(T)$ is the characteristic recovery time. For convenience, the same expression can be rewritten as 
\begin{equation} 
\mathrm{DCR}(t) = \text{DCR}_\text{0} \left( 1 - \beta(T) \left( 1-e^{-t/\tau(T)} \right) \right), 
\label{eq:annealing_exp}
\end{equation} 
where $\text{DCR}_{0}$ is the DCR at the beginning of the annealing process and $\beta(T)$ is the fraction of the initial DCR that can be recovered through annealing. The residual DCR fraction  after long annealing times is given by $\mathrm{DCR}_\infty/\text{DCR}_\text{0}=1-\beta(T)$.

During LHC operation, radiation-induced defects are continuously generated, while room-temperature annealing simultaneously acts to reduce the defect population. Since defects produced at different times experience different annealing histories, the DCR at a given time depends on the full irradiation history, including both the rate of radiation-induced damage build-up and the subsequent annealing of previously generated defects. A more realistic description can therefore be obtained by expressing the DCR as the convolution of the defect production rate with an annealing response function:
\begin{equation} 
\mathrm{DCR}(t) = \text{DCR}_0 + a \int_{0}^t \phi(t') R\!\left(t-t',T\right) dt', \label{eq:convolution} 
\end{equation} 
where $\mathrm{DCR}_0$ is the pre-irradiation DCR at
the considered operating temperature, $\phi(t')=\mathrm{d}\Phi/\mathrm{d}t'$ is the radiation exposure rate and $a$ is the DCR increase per unit radiation exposure in the absence of annealing.
In the present study, $\Phi$ represents the accumulated 1-MeV neutron-equivalent fluence, although the formalism can be extended to other radiation-damage metrics.

$R(\Delta t,T)$ is the annealing response function, describing the fraction of radiation-induced damage surviving after an annealing time $\Delta t$ at temperature $T$. The response function implicitly accounts for the coexistence of multiple defect populations characterized by different annealing kinetics and activation energies. More refined descriptions, including dedicated annealing intervals, can be readily incorporated within the same formalism by modifying the response function.
For the exponential parameterization of Eq.~(\ref{eq:annealing_exp}), the response function is given by 

\begin{equation} 
R(\Delta t,T) = 1 - \beta(T) \left( 1 - e^{-\Delta t/\tau(T)} \right). 
\label{eq:Rexp} 
\end{equation} 

Equation~(\ref{eq:convolution}) can be evaluated numerically by discretizing the irradiation history into time intervals of duration $\Delta t$. The DCR at time step $i$ can then be expressed as
\begin{equation} 
\mathrm{DCR}_i = \mathrm{DCR}_0 + a \sum_{j=0}^{i} \Delta\Phi_j\, R(t_i-t_j,T), \label{eq:convolution_discrete} 
\end{equation} 
where $\Delta\Phi_j=\Phi(t_{j})-\Phi(t_{j-1})$ is the radiation exposure accumulated between consecutive time points and $R(t_i-t_j,T)$ accounts for the annealing experienced by damage generated at time $t_j$ up to the evaluation time $t_i$.
However, for the exponential response function of Eq.~(\ref{eq:Rexp}), an equivalent recursive formulation can be derived in Laplace space. This approach avoids the explicit evaluation of the full irradiation history at each time step and replaces the double summation with a recursive relation, considerably reducing the computational time required for long irradiation histories with fine time discretization~\cite{Brigida:2004ff}.

\begin{figure}
    \centering
    \includegraphics[width=\columnwidth]{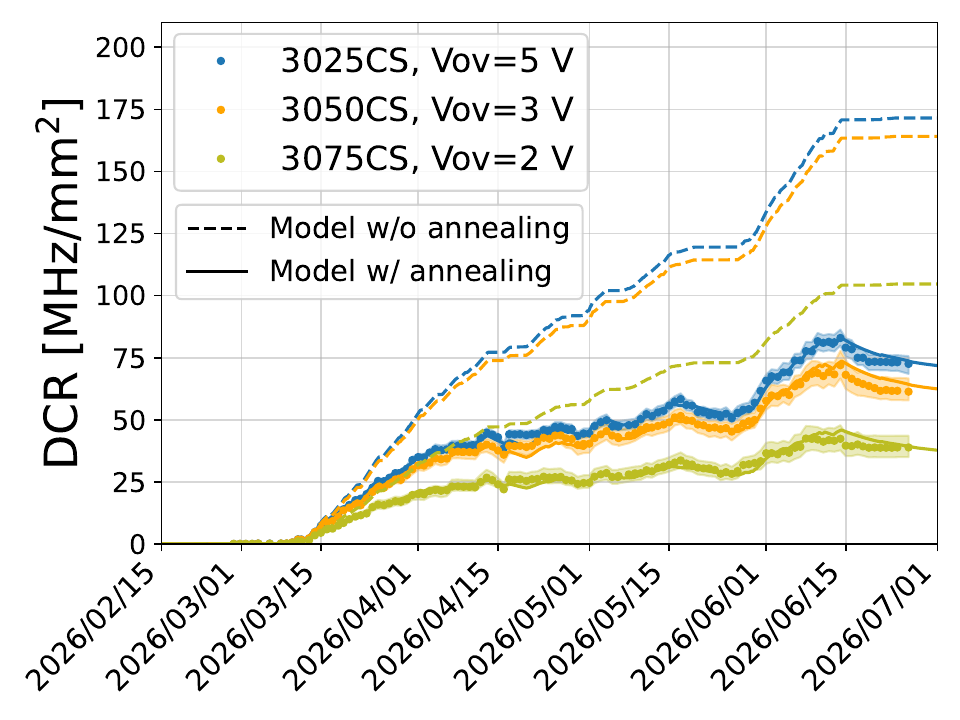}
    \caption{DCR evolution of the three MON SiPMs during the 2026 irradiation campaign, with the S13360-3025CS operated at 5~V, the S13360-3050CS at 3~V and the S13360-3075CS at 2~V overvoltage. The measured DCR trends (markers) are fitted with the annealing model described by Eq.~(\ref{eq:convolution_discrete}) (solid lines). The corresponding evolution in the absence of annealing is also shown (dashed lines).}
    \label{fig:model}
\end{figure}

To assess the proposed model, the DCR evolution measured during the 2026 irradiation campaign was compared with the predictions of Eq.~(\ref{eq:convolution_discrete}) for the three MON SiPMs. Figure~\ref{fig:model} presents the results for the S13360-3025CS operated at 5~V overvoltage, the S13360-3050CS at 3~V and the S13360-3075CS at 2~V.
The solid lines represent the best-fit predictions including annealing effects, while the dashed lines show the corresponding evolution in the absence of annealing ($\beta=0$).
The systematic deviation of the model without annealing from the measurements demonstrates that radiation-damage build-up alone cannot reproduce the observed DCR evolution. In contrast, the full model reproduces the measurements within their uncertainties for all three MON SiPMs, including the observed DCR reduction during periods without collisions and after the end of data taking, highlighting the significant contribution of room-temperature annealing throughout the irradiation campaign.

\begin{table}[!t]
\centering
\begingroup
\footnotesize
\color{black}

\begin{tblr}{
  width=0.98\columnwidth,
  colspec={
    Q[l,m,wd=1.9cm]
    Q[c,m,wd=0.7cm]
    X[c,m,wd=1.8cm]
    X[c,m]
    X[c,m]
  },
  colsep=2pt,
  row{1}={bg=TableHeader},
  row{2}={bg=RowOne},
  row{3}={bg=RowTwo},
  row{4-5}={bg=RowThree},
  cell{2}{1}={bg=GroupOne},
  cell{3}{1}={bg=GroupTwo},
  cell{4-5}{1}={bg=GroupThree},
  hlines={0.28pt,black!38},
  vlines={0.28pt,black!40},
  vline{1,2,3,4,5,6}={0.95pt,black!80},
  hline{1,2,3,4,5}={1.0pt,black!80},
}

SiPM model S13360 & $V_{\mathrm{OV}}$ (V) & $a$ $\left( \frac{\mathrm{MHz/mm^2}}{10^9 \mathrm{n_{eq}/cm^2}} \right)$ & $\beta$ & $\tau$ (days) \\

3025CS & 5 & $7.8 \pm 0.3$ & $0.60 \pm 0.02$ & $9.8 \pm 1.8$ \\

3050CS & 3 & $7.5 \pm 0.4$ & $0.64 \pm 0.02$ & $9.6 \pm 2.0$ \\

3075CS & 2 & $4.8 \pm 0.2$ & $0.66 \pm 0.01$ & $11.7 \pm 1.8$ \\

\end{tblr}
\endgroup
\caption{Best-fit parameters of the annealing model in Eq.~(\ref{eq:convolution_discrete}) for the three MON SiPMs at room temperature during the 2026 irradiation campaign, where $a$ is the radiation-induced DCR increase per unit fluence, $\beta$ the recoverable fraction, and $\tau$ the characteristic annealing time.}
\label{tab:modelpar}
\end{table}

The best-fit parameters are reported in Table~\ref{tab:modelpar}. The recoverable fraction $\beta$ at room temperature ranges from 0.60 to 0.66, , corresponding to an average residual DCR fraction of approximately 37\% after annealing, while the characteristic annealing time $\tau$ varies between $9.6\pm2.0$ and $11.7\pm1.8$ days. These timescales are broadly consistent with those expected from the Arrhenius relation of Eq.~(\ref{eq:arrhenius}) at temperatures close to the average value measured during the irradiation campaign. 
It is worth noting that the reported fit results were obtained without correcting the DCR for temperature variations during the campaign. Repeating the fits after normalizing the measured DCR values to the average operating temperature of $20.6\,^\circ$C, assuming a DCR-halving temperature of $T_{1/2}=10.5,^\circ$C, yields negligible changes in $a$ and $\beta$, while $\tau$ decreases by approximately one day, remaining compatible with the original values within their uncertainties.

\begin{figure}[!t]
    \centering
    \includegraphics[width=\columnwidth]{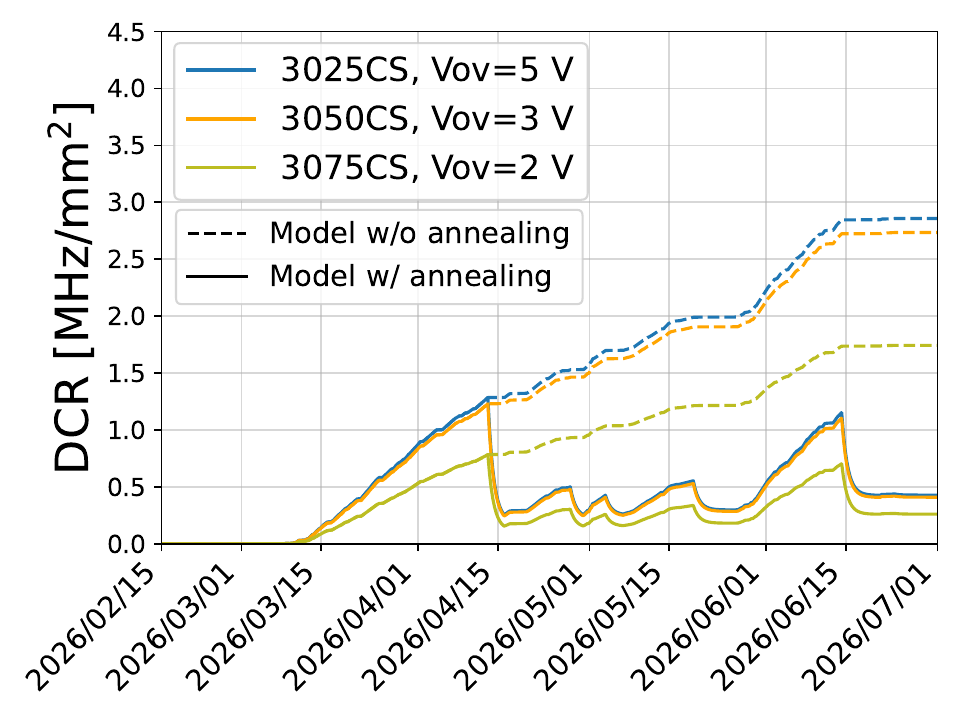}
    \caption{Evolution of the predicted DCR for the three MON SiPMs, with the S13360-3025CS operated at 5~V, the S13360-3050CS at 3~V, and the S13360-3075CS at 2~V overvoltage. The calculation uses the irradiation history observed during the 2026 campaign, assuming operation at $-40\,^\circ$C during data taking and periodic annealing at $80\,^\circ$C during periods without data taking and shutdowns. The corresponding evolution in the absence of annealing is also shown (dashed lines). }
    \label{fig:ColdModel}
\end{figure}

The fitted model can be used to investigate the DCR evolution under low-temperature operation at approximately $-40\,^\circ$C, combined with periodic annealing cycles at $80\,^\circ$C during periods without data taking. At such a low operating temperature, annealing is assumed to be negligible, with significant defect recovery occurring only during the dedicated $80\,^\circ$C annealing cycles.
As an illustrative estimate of the expected performance under these conditions, the DCR evolution of the three MON SiPMs was extrapolated using the same irradiation history and data-taking conditions of the 2026 campaign. Annealing cycles are assumed to take place only during intervals of at least two consecutive days without data taking.
The convolution formalism of Eq.~(\ref{eq:convolution_discrete}) was retained, with the best-fit parameter $a$ reduced by a factor of 60, based on the DCR reduction observed between the last measurement in the ALICE experiment at room temperature and the subsequent measurement at $-40\,^\circ$C, as shown in Figure~\ref{fig:DCRComparison}. A recoverable fraction $\beta=0.85$ was assumed, corresponding to a residual DCR of 15\%.
This assumes that the combined recovery observed during prolonged room-temperature annealing and the subsequent treatment at $80\,^\circ$C can be directly achieved through the dedicated annealing cycles at $80\,^\circ$C.
An effective characteristic annealing time of $\tau=1$~day was assumed.
Figure~\ref{fig:ColdModel} shows the predicted DCR evolution for the three MON SiPMs under the assumed $-40\,^{\circ}$C operating scenario. The DCR remains below approximately $1.5~\mathrm{MHz/mm^2}$ for all investigated configurations throughout the 2026 irradiation history, and below $1~\mathrm{MHz/mm^2}$ for the S13360-3075CS operated at 2~V overvoltage, demonstrating the importance of periodic annealing to mitigate the DCR.

As a final example, the same model was applied to predict the DCR evolution of the investigated SiPM technologies during the first year of ALICE~3 data taking in the region of the RICH photodetector. The assumed running period consists of six months of pp collisions at $\sqrt{s}=14$~TeV, from May to October 2036, followed by Pb--Pb collisions at $\sqrt{s_{\rm NN}}=5.52$~TeV throughout November. The corresponding expected integrated luminosities are 3~fb$^{-1}$ and 5.6~nb$^{-1}$, with expected accumulated fluences of $1\times10^{11}$ and $1.29\times10^9$~1-MeV n$_{\text{eq}}$ cm$^{-2}$, respectively. 
SiPM operation at $-40\,^\circ$C is assumed during data taking. Four annealing cycles at $80\,^\circ$C are assumed, distributed throughout the pp running period, with the last immediately preceding the Pb--Pb run.

\begin{figure}[!t]
    \centering
\includegraphics[width=\columnwidth]{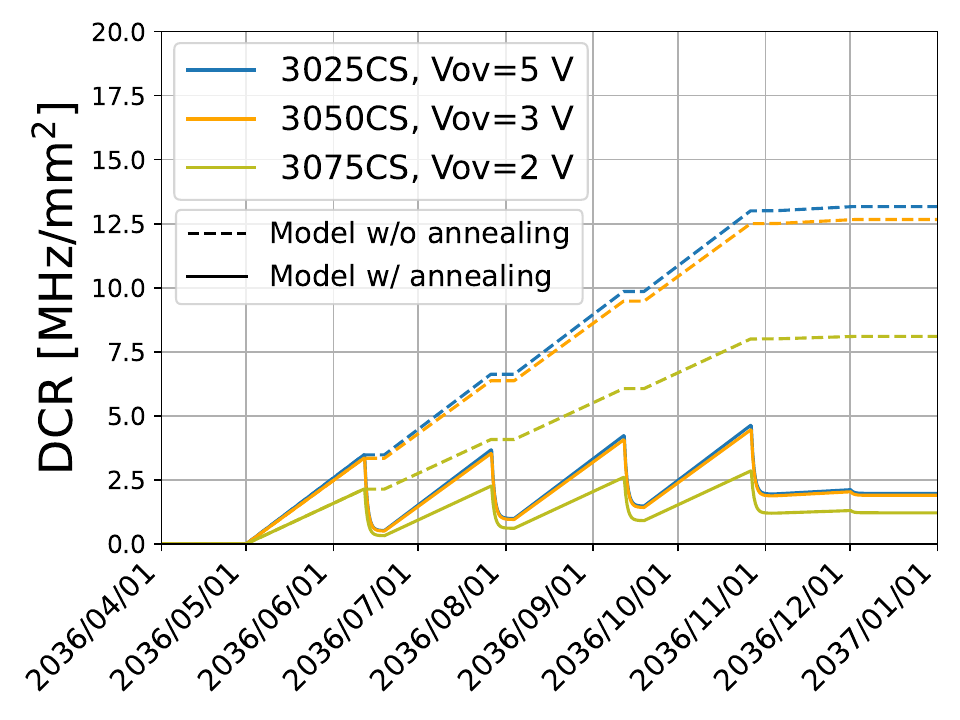}
    \caption{Predicted DCR evolution for the three MON SiPMs in the ALICE~3 RICH photodetector region, with the S13360-3025CS operated at 5~V, the S13360-3050CS at 3~V, and the S13360-3075CS at 2~V overvoltage. The scenario assumes operation at $-40\,^\circ$C during six months of pp collisions followed by one month of Pb--Pb collisions,  with four annealing cycles at $80\,^\circ$C distributed over a total of four weeks. The corresponding evolution in the absence of annealing is also shown (dashed lines).}
    \label{fig:ColdModelAlice3}
\end{figure}

Figure~\ref{fig:ColdModelAlice3} shows the corresponding DCR evolution, with predicted values reaching the MHz/mm$^2$ level and the S13360-3075CS SiPMs exhibiting significantly better performance than the other investigated configurations under these conditions.
Compared to the scenario in Figure~\ref{fig:ColdModel}, where a substantial fraction of the radiation exposure accumulates before the first annealing cycle, these results emphasize the importance of distributing annealing periods more uniformly throughout the data-taking campaign to prevent excessive increases in DCR.
SiPMs based on similar technologies as the tested $3\times3$~mm$^2$ ones, but with smaller active areas down to $1\times1$~mm$^2$, could offer improved performance in applications requiring single-photon sensitivity, such as the ALICE~3 RICH detector.

\section{Conclusions}
\label{sec:conc}

This work investigated how the response of 18 Hamamatsu S13360 SiPMs with SPAD pitches of 25, 50, and 75~$\upmu$m, irradiated and thermally annealed during two consecutive LHC data-taking years varied with time.
Unlike conventional studies performed at dedicated irradiation facilities, the measurements were carried out under realistic operating conditions in the ALICE experiment.

The monitoring of the three biased MON SiPMs provided direct evidence of room-temperature annealing during both data taking periods and periods without collisions, with a reduction of the DCR to approximately 37\% of its value before recovery. The subsequent annealing treatment at $80\,^\circ$C further reduced the DCR to approximately 40\% of its pre-treatment value, corresponding to an overall recovery of about 85\% of the radiation-induced DCR.
Cooling from $+25\,^\circ$C to $-40\,^\circ$C provided an additional DCR reduction by factors of approximately 65--80 for the CS samples and 90--115 for the UVE variants, which also exhibited systematically lower DCR values after irradiation. Among the investigated operating conditions, the $75~\upmu$m SiPMs at 2~V overvoltage provided the most favorable compromise, combining the lowest DCR with PDE comparable to, and higher gain than, the $50~\upmu$m ones at 3~V. Independent waveform measurements supported the current-based DCR estimates and showed no significant dependence of optical crosstalk on the accumulated radiation exposure.

The measured DCR time evolution was successfully reproduced by a phenomenological ageing model accounting for radiation-damage build-up and annealing, yielding room-temperature recovery timescales of approximately 10 days.
Its application to illustrative operating scenarios, such as those envisaged for the ALICE~3 RICH detector, demonstrates its potential to predict the DCR evolution under future experimental conditions.
These results provide quantitative guidance for the selection of SiPMs and the optimization of operating conditions and annealing strategies in future high-energy physics experiments employing SiPM-based photodetectors.

\begin{acknowledgements}
The authors thank Yury Melikyan for his support during the installation of the irradiation setup and the measurements.
The authors are grateful to Hartmut Hillemanns for providing the radiation monitoring data from the PH-RADMON dosimeters.
The authors also thank Antoine Junique for the assembly of the boards used for SiPM characterization.
Finally, the authors acknowledge the ALICE Collaboration for providing the facilities and organizational support throughout the entire measurement campaign.
\end{acknowledgements}

\textbf{Funding}
The authors did not receive support from any organization for the submitted work.

\textbf{Conflict of interest}
The authors have no competing interests to declare that are relevant to the content of this article.

\textbf{Data availability} The datasets analyzed for this study are available from the corresponding authors upon reasonable request.

\textbf{Code availability} Code and software will be made available on reasonable request.

\textbf{Author contribution} 
All authors contributed to the study conception and design. Material preparation, data collection and analysis were performed by M.N. Mazziotta, N. Nicassio, V. Peskov and M. K. Odeyinde. The first draft of the manuscript was written by M.N. Mazziotta and N. Nicasso and all authors commented on previous versions of the manuscript. All authors read and approved the final manuscript.

\bibliographystyle{spphys}       
\bibliography{SiPMIrradALICE}   

@article{ATLAS:2019epb,
    author = "Aaboud, Morad and others",
    collaboration = "ATLAS",
    title = "{Modelling radiation damage to pixel sensors in the ATLAS detector}",
    eprint = "1905.03739",
    archivePrefix = "arXiv",
    primaryClass = "physics.ins-det",
    reportNumber = "CERN-EP-2019-061",
    url = "https://doi.org/10.1088/1748-0221/14/06/P06012",
    journal = "JINST",
    volume = "14",
    number = "06",
    pages = "P06012",
    year = "2019"
}

@article{Pena-Rodriguez:2026znm,
    author = {Pe{\~n}a-Rodr{\'\i}guez, J. and F{\"o}rtsch, J. and Pauly, C. and Kampert, K. -H.},
    title = "{Neutron irradiation damage on Silicon Photomultipliers and in-situ current annealing studies for the CBM RICH detector}",
    url = "https://doi.org/10.1016/j.nima.2026.171654",
    journal = "Nucl. Instrum. Meth. A",
    volume = "1090",
    pages = "171654",
    year = "2026"
}

@article{Gundacker:2020cnv,
    author = "Gundacker, Stefan and Heering, Arjan",
    title = "{The silicon-photomultiplier: fundamentals and applications of a modern solid-state photon detector}",
    url = "https://doi.org/10.1088/1361-6560/ab7b2d",
    journal = "Phys. Med. Biol.",
    volume = "65",
    number = "17",
    pages = "17TR01",
    year = "2020"
}

@article{Garutti:2018hfu,
    author = "Garutti, E. and Musienko, Yu.",
    title = "{Radiation damage of SiPMs}",
    eprint = "1809.06361",
    archivePrefix = "arXiv",
    primaryClass = "physics.ins-det",
    journal = "Nucl. Instrum. Meth. A",
    volume = "926",
    pages = "69--84",
    year = "2019",
    url = "https://doi.org/10.1016/j.nima.2018.10.191"
}

@article{Mitchell:2022scz,
    author = "Mitchell, Lee and Phlips, Bernard and Johnson, W. Neil and Johnson-Rambert, Mary and Woolf, Richard and Mazzi, Alberto and Gola, Alberto",
    title = "{Radiation damage assessment of SiPMs for scintillation detectors}",
    journal = "Nucl. Instrum. Meth. A",
    volume = "1040",
    pages = "167163",
    year = "2022",
    url = "https://doi.org/10.1016/j.nima.2022.167163"
}

@article{DeAngelis:2022jgd,
    author = "De Angelis, Nicolas and others",
    title = "{Temperature dependence of radiation damage annealing of Silicon Photomultipliers}",
    eprint = "2212.08474",
    archivePrefix = "arXiv",
    primaryClass = "astro-ph.IM",
    url = "https://doi.org/10.1016/j.nima.2022.167934",
    journal = "Nucl. Instrum. Meth. A",
    volume = "1048",
    pages = "167934",
    year = "2023"
}

@article{Tsang:2016cmc,
    author = "Tsang, T. and Rao, T. and Stoll, S. and Woody, C.",
    title = "{Neutron radiation damage and recovery studies of SiPMs}",
    url = "https://doi.org/10.1088/1748-0221/11/12/P12002",
    journal = "JINST",
    volume = "11",
    number = "12",
    pages = "P12002",
    year = "2016"
}

@article{Zhang:2025ijg,
    author = "Zhang, Weibin and Preins, Sean and Huang, Jiajun and Paul, Sebouh J. and Milton, Ryan and Rodriguez, Miguel and Carney, Peter and Tsiao, Ryan and Abdelkadous, Yousef and Arratia, Miguel",
    title = "{First-ever deployment of a SiPM-on-tile calorimeter in a collider: a parasitic test with 200 GeV p p collisions at RHIC}",
    eprint = "2501.08586",
    archivePrefix = "arXiv",
    primaryClass = "physics.ins-det",
    url = "https://doi.org/10.1088/1748-0221/20/06/P06029",
    journal = "JINST",
    volume = "20",
    number = "06",
    pages = "P06029",
    year = "2025"
}

@article{Altamura:2025ajm,
    author = "Altamura, A. R. and others",
    title = "{Beam test studies for a SiPM-based RICH detector prototype for the future ALICE~3 experiment}",
    eprint = "2601.12511",
    archivePrefix = "arXiv",
    primaryClass = "physics.ins-det",
    url = "https://doi.org/10.1140/epjc/s10052-025-14287-7",
    journal = "Eur. Phys. J. C",
    volume = "85",
    number = "5",
    pages = "578",
    year = "2025"
}

@article{ALICE3_loi,
    author = "{ALICE Collaboration}",
    collaboration = "ALICE",
    title = "{Letter of intent for ALICE 3: A next generation heavy-ion experiment at the LHC}",
    eprint = "2211.04384",
    archivePrefix = "arXiv",
    primaryClass = "nucl-ex",
    journal = "CERN-LHCC-2022-009",
    year = "2022",
    url = "https://cds.cern.ch/record/2803563"
}

@techreport{Dainese:2925455,
      author        = "Dainese, A and Di Mauro, A",
      title         = "{Scoping document for the ALICE 3 detector}",
      institution   = "CERN",
      reportNumber  = "CERN-LHCC-2025-002, LHCC-G-185",
      address       = "Geneva",
      year          = "2025",
      url           = "https://cds.cern.ch/record/2925455",
}

@article{Moll:2002tn,
    author = "Moll, M. and Fretwurst, E. and Lindstrom, G. and Kuhnke, M.",
    title = "{Relation between microscopic defects and macroscopic changes in silicon detector properties after hadron irradiation}",
    url = "https://doi.org/10.1016/S0168-583X(01)00866-7",
    journal = "Nucl. Instrum. Meth. B",
    volume = "186",
    pages = "100--110",
    year = "2002"
}

@article{Calvi:2018ulw,
    author = "Calvi, M. and Carniti, P. and Gotti, C. and Matteuzzi, C. and Pessina, G.",
    title = "{Single photon detection with SiPMs irradiated up to 10$^{14}$ cm$^{-2}$ 1-MeV-equivalent neutron fluence}",
    eprint = "1805.07154",
    archivePrefix = "arXiv",
    primaryClass = "physics.ins-det",
    url = "https://doi.org/10.1016/j.nima.2019.01.013",
    journal = "Nucl. Instrum. Meth. A",
    volume = "922",
    pages = "243--249",
    year = "2019"
}

@article{Bornheim:2023cms,
    author = "Bornheim, A. and Lustermann, W. and Stachon, K. and {Reales Guti{\'e}rrez}, G. and Benaglia, A. and De Guio, F. and Ghezzi, A. and Lucchini, M. T. and Malberti, M. and others",
    title = "{Integration of thermo-electric coolers into the CMS MTD SiPM arrays for operation under high neutron fluence}",
    eprint = "2306.00818",
    archivePrefix = "arXiv",
    primaryClass = "physics.ins-det",
    url = "https://doi.org/10.1088/1748-0221/18/08/P08020",
    journal = "JINST",
    volume = "18",
    number = "08",
    pages = "P08020",
    year = "2023"
}

@misc{iseg:SHR,
    author = {{iseg Spezialelektronik GmbH}},
    title = {{SHR -- Desktop High Voltage Source Measure Unit}},
    url = {https://iseg-hv.com/shr/},
    note = {Accessed: 23 October 2026}
}

@article{Mateu:2018PHRADMON,
    author = "Mateu, Isidre and Glaser, Maurice and Gorine, Georgi and Moll, Michael and Pezzullo, Giuseppe and Ravotti, Federico",
    title = "{ReadMON: A Portable Readout System for the CERN PH-RADMON Sensors}",
    journal = "IEEE Trans. Nucl. Sci.",
    volume = "65",
    number = "8",
    pages = "1700--1707",
    year = "2018",
    url = "https://doi.org/10.1109/TNS.2017.2784684"
}

@article{Qiang:2012zh,
    author = "Qiang, Yi and Zorn, Carl and Barbosa, Fernando and Smith, Elton",
    title = "{Radiation Hardness Tests of SiPMs for the JLab Hall D Barrel Calorimeter}",
    eprint = "1207.3743",
    archivePrefix = "arXiv",
    primaryClass = "physics.ins-det",
    reportNumber = "JLAB-PHY-11-1522",
    url = "https://doi.org/10.1016/j.nima.2012.10.015",
    journal = "Nucl. Instrum. Meth. A",
    volume = "698",
    pages = "234--241",
    year = "2013"
}

@techreport{CERN-LHCC-2024-004,
      title         = "{Technical Design Report of the ALICE Forward Calorimeter
                       (FoCal)}",
      institution   = "CERN",
      reportNumber  = "CERN-LHCC-2024-004, ALICE-TDR-022",
      address       = "Geneva",
      year          = "2024",
      url           = "https://cds.cern.ch/record/2890281",
}

@article{Huang:2025njv,
    author = "Huang, Jiajun and Preins, Sean and Tsiao, Ryan and Rodriguez, Miguel and Schmookler, Barak and Arratia, Miguel",
    title = "{Measurement of SiPM Dark Currents and Annealing Recovery for Fluences Expected in ePIC Calorimeters at the Electron-Ion Collider}",
    eprint = "2503.14622",
    url = {https://doi.org/10.48550/arXiv.2503.14622},
    archivePrefix = "arXiv",
    primaryClass = "physics.ins-det",
    month = "3",
    year = "2025"
}

@misc{BINDER:MKFT720,
    author       = {{BINDER GmbH}},
    title        = {{MKFT 720} -- Dynamic Climate Chamber},
    howpublished = {\url{https://www.binder-world.com/int-en/products/climate-chambers/dynamic-climate-chambers/product/mkft-720}},
    note         = {Accessed: October 2026},
    year         = {2026}
}

@manual{Keithley:2410,
    author       = {{Keithley Instruments}},
    title        = {{Model 2410 1100 V SourceMeter Instrument -- Service Manual}},
    year         = {2017},
    number       = {2410-902-01C},
    url          = {https://www.tek.com/-/media/documents/2410-902-01c_apr2017_service.pdf}
}

@techreport{LeCroy:612M,
    author      = {S. Inaba and E. Inoue and M. Ikeda
                   and M. Ikeno and S. Shimazaki
                   and Y. Watase},
    title       = {{NIM Standard Modules for Counter
                    Experiments at the KEK}},
    institution = {National Laboratory for High Energy Physics (KEK)},
    number      = {KEK-EXP. FACILITIES-77-2},
    year        = {1977},
    month       = jun,
    pages       = {78--80},
    note        = {Specifications of the LeCroy 612M amplifier},
    url         = {https://www.quark.kj.yamagata-u.ac.jp/report/etc/NIM.pdf}
}

@misc{LeCroy:WaveRunner8104,
    author       = {{Teledyne LeCroy}},
    title        = {{WaveRunner 8104 Digital Oscilloscope}},
    howpublished = {\url{https://www.teledynelecroy.com/oscilloscope/oscilloscopemodel.aspx?modelid=9720}},
    note         = {Accessed: October 2026}
}

@article{Otte2017SiPM,
    author  = {Otte, Adam Nepomuk and Garcia, Distefano
               and Nguyen, Thanh and Purushotham, Dhruv},
    title   = {Characterization of three high efficiency and blue
               sensitive silicon photomultipliers},
    journal = {Nuclear Instruments and Methods in Physics
               Research Section A},
    volume  = {846},
    pages   = {106--125},
    year    = {2017},
    url     = {https://doi.org/10.1016/j.nima.2016.09.053},
    eprint  = {1606.05186},
    archivePrefix = {arXiv}
}

@article{Acerbi2026DarkSide,
    author        = {F. Acerbi and others},
    title         = {Cryogenic characterisation of the {FBK NUV-HD-cryo} Silicon Photomultipliers for the {DarkSide-20k} dark matter experiment},
    year          = {2026},
    eprint        = {2610.18223},
    archivePrefix = {arXiv},
    primaryClass  = {physics.ins-det},
    url           = {https://doi.org/10.48550/arXiv.2610.18223}
}

@article{Witola2025,
    author  = {Witola, Lukas},
    title   = {Performance of the {LHCb} Scintillating Fibre Tracker in Run 3},
    journal = {Nucl. Instrum. Meth. A},
    volume  = {1079},
    pages   = {170606},
    year    = {2025},
    url     = {https://doi.org/10.1016/j.nima.2025.170606}
}

@article{Acerbi2023ProtonXray,
    author  = {Acerbi, F. and Altamura, A. R. and
               Di Ruzza, B. and Merzi, S. and Gola, A.},
    title   = {Radiation damage effects of protons and X-rays
               on silicon photomultipliers},
    journal = {Nucl. Instrum. Meth. A},
    volume  = {1047},
    pages   = {167791},
    year    = {2023},
    url     = {https://doi.org/10.1016/j.nima.2022.167791}
}

@manual{Hamamatsu_S13360,
  author       = {{Hamamatsu Photonics K.K.}},
  title        = {{MPPC (Multi-Pixel Photon Counter):
                   S13360 Series}},
  organization = {Hamamatsu Photonics K.K.},
  note         = {Datasheet KAPD1052E},
  url          = {https://www.hamamatsu.com/content/dam/hamamatsu-photonics/sites/documents/99_SALES_LIBRARY/ssd/s13360_series_kapd1052e.pdf}
}

@article{Brigida:2004ff,
    author = "Brigida, M. and others",
    title = "{A new Monte Carlo code for full simulation of silicon strip detectors}",
    url = "https://doi.org/10.1016/j.nima.2004.05.127",
    journal = "Nucl. Instrum. Meth. A",
    volume = "533",
    pages = "322--343",
    year = "2004"
}

@article{Cordelli:2018kgh,
    author = {Cordelli, M. and Diociaiuti, E. and Ferrari, A. and Miscetti, S. and M{\"u}ller, S. and Pezzullo, G. and Sarra, I.},
    title = "{An induced annealing technique for SiPMs neutron radiation damage}",
    eprint = "1804.09792",
    archivePrefix = "arXiv",
    primaryClass = "physics.ins-det",
    url = "https://doi.org/10.1088/1748-0221/16/12/T12012",
    journal = "JINST",
    volume = "16",
    number = "12",
    pages = "T12012",
    year = "2021"
}

@article{Merzi:2024SiPM,
  author  = {Merzi, Stefano and Acerbi, Fabio and
             Aicardi, Corinne and Fiore, Daniela and
             Goiffon, Vincent and Gola, Alberto Giacomo and
             Marcelot, Olivier and Materne, Alex and
             Saint-Pe, Olivier},
  title   = {Radiation Damage on Silicon Photomultipliers
             from Ionizing and Non-Ionizing Radiation
             of Low-Earth Orbit Operations},
  journal = {Sensors},
  volume  = {24},
  number  = {15},
  pages   = {4990},
  year    = {2024},
  url     = {https://doi.org/10.3390/s24154990}
}

@article{Altamura:2022SiPM,
  author  = {Altamura, Anna Rita and Acerbi, Fabio and
             Nociforo, Chiara and Regazzoni, Veronica and
             Mazzi, Alberto and Gola, Alberto},
  title   = {Characterization of Silicon Photomultipliers
             after proton irradiation up to
             {$10^{14}$} {$n_{eq}/cm^2$}},
  journal = {Nucl. Instrum. Methods Phys. Res. A},
  volume  = {1040},
  pages   = {167284},
  year    = {2022},
  url     = {https://doi.org/10.1016/j.nima.2022.167284}
}

@phdthesis{Moll:1999kvv2,
  author       = {Moll, Michael},
  title        = {Radiation Damage in Silicon Particle Detectors:
                  Microscopic Defects and Macroscopic Properties},
  school       = {University of Hamburg},
  year         = {1999},
  reportNumber = {DESY-THESIS-1999-040},
  url          = {https://bib-pubdb1.desy.de/record/300958}
}

@article{NICASSIO2026171455,
title = {Designing the ALICE 3 bRICH detector: Simulation studies and beam test results},
journal = {Nucl. Instrum. Meth. A},
volume = {1087},
pages = {171455},
year = {2026},
issn = {0168-9002},
url = {https://doi.org/10.1016/j.nima.2026.171455},
author = {N. Nicassio and L. Congedo and G. {De Robertis} and D. {Di Bari} and A. {Di Mauro} and D. {Durini Romero} and M. Giliberti and T. Kiss and F. Licciulli and A. Liguori and L. Lorusso and M.N. Mazziotta and E. Nappi and G. Paic and G. Panzarini and R. Pillera and G. Volpe}
}

@article{Pestotnik:2024SiPM,
  author  = {Pestotnik, Rok and Consuegra, Dania
             and Dolenec, Rok and Korpar, Samo
             and Kri{\v{z}}an, Peter and Seljak, Andrej},
  title   = {{Silicon photomultipliers for future HEP experiments}},
  journal = {Nucl. Instrum. Meth. A},
  volume  = {1068},
  pages   = {169776},
  year    = {2024},
  url = {https://doi.org/10.1016/j.nima.2024.169776}
}

@article{Melikyan2025FIT,
    author        = {Melikyan, Yury},
    collaboration = {ALICE},
    title         = {Status and performance of the {ALICE} Fast Interaction Trigger},
    journal       = {PoS},
    volume        = {ICHEP2024},
    pages         = {921},
    year          = {2025},
    url = {https://doi.org/10.22323/1.476.0921},
}

\end{document}